\documentclass[12pt]{article}

\usepackage{placeins}
\usepackage{pifont}
\usepackage{graphicx}
\usepackage{booktabs}
\usepackage{multirow}
\usepackage{amsmath}
\usepackage{amssymb}
\usepackage{lmodern}
\usepackage{rotating}
\usepackage{float}
\usepackage{lscape}
\usepackage{mathtools}
\usepackage{amsthm}
\usepackage{longtable}
\usepackage{caption}
\usepackage{tabularx}
\usepackage{array}
\usepackage{xcolor}
\usepackage{bbold}
\usepackage[T1]{fontenc}
\usepackage[a4paper,left=2.5cm,right=2.5cm,top=3cm,bottom=3cm]{geometry}
\usepackage[flushleft]{threeparttable}

\usepackage[style=authoryear-comp, backend=bibtex, maxcitenames=2, maxbibnames=99 ,dashed=false]{biblatex}
\bibliography{../../Paper_SPMD/arxiv_version_2/self_matching}

\usepackage{hyperref}

\theoremstyle{definition}

\begin{document}

\title{Self-Controlled Case Series with Interval-Censored Events}
\date{}
\author{Robin Denz$^1$, Nina Timmesfeld$^1$ \\ \\ $^1$Ruhr-University Bochum \\ Department of Medical Informatics, Biometry and Epidemiology}

\maketitle

\begin{abstract}
	\textbf{Purpose:} To extend the self-controlled case series (SCCS) method to events whose dates are only known to lie within an interval, as is sometimes the case for outpatient diagnoses in German health claims data.
	\par
	\textbf{Methods:} We derived an extended likelihood for the SCCS under interval-censored events, allowing constant, piecewise constant and smooth baseline event rates. In two simulation studies, we compared the method with the SCCS using exact dates and with midpoint, random and right-endpoint imputation, varying the baseline rate, interval width and interval-generating process, including event-triggered visits. We applied it to febrile convulsions after MMR vaccination with artificially interval-censored event dates.
	\par
	\textbf{Results:} Naive imputation methods were biased in all settings (bias of the log rate ratio -0.17 to -0.77). With a piecewise constant or M-spline baseline rate, the proposed estimator was approximately unbiased with near-nominal confidence interval coverage, even under misspecification; a constant baseline rate was biased when the true rate was piecewise constant. Standard errors were about 40\% (90-day intervals) and about twice (180-day intervals) as large as with exact dates. Bias remained small when visits depended on unmeasured characteristics or exposure, but appeared when events triggered visits. In the example, imputation biased the exact-date rate ratio (1.96) to 0.64--1.34 for 30--90-day intervals, whereas the proposed estimator gave 1.73--2.02.
	\par
	\textbf{Conclusions:} The SCCS can be applied to interval-censored events without imputation, provided the baseline event rate is modelled correctly and the intervals are non-informative about event times. The method is implemented in the R package \texttt{icenSCCS}.
	\par\medskip
	\emph{Keywords: self-controlled, interval censoring, claims data, confounding} 
\end{abstract}

\newpage

\fbox{
	\parbox{0.95\linewidth}{
		\textbf{Key Points:}
		\par
		\begin{itemize}
			\item Outpatient diagnoses in German health claims data are dated only to an interval, which standard self-controlled case series methods cannot handle.
			\item We extend the self-controlled case series likelihood to interval-censored events without imputing event dates.
			\item Imputing a single date (midpoint, endpoint or random) biased results in every simulated setting, whereas the new estimator was approximately unbiased.
			\item Valid results require a flexible model of the baseline event rate and intervals that the event does not trigger; precision decreases as intervals widen.
			\item The method is available in the R package \texttt{icenSCCS} and is illustrated with febrile convulsions after MMR vaccination.
		\end{itemize}
	}
}

\par\bigskip

\fbox{
	\parbox{0.95\linewidth}{
		\textbf{Plain Language Summary:}
		\par\medskip
		Researchers often ask whether a vaccine or medicine briefly raises the risk of a sudden health problem. A widely used approach compares each affected person with themselves: how often does the problem occur in the weeks after vaccination versus other times? However, it needs exact event dates, whereas in German health insurance data outpatient diagnoses are only known to fall within a period of up to three months, much longer than the weeks of interest. A common workaround is guessing a single date, such as the middle. We developed a method that uses the whole period instead of guessing a date. In computer simulations, guessing a single date gave wrong results in every situation, typically hiding real effects. Our method was accurate if changes in the event rate over time were modelled flexibly and the event itself did not trigger health care contacts. It was less precise than with exact dates, especially for longer periods. In a real example (seizures with fever after measles, mumps and rubella vaccination), guessing weakened or reversed the apparent effect, while our method stayed close to the exact-date result. The method is freely available in the R package \texttt{icenSCCS}.
	}
}

\newpage

\section{Introduction} \label{chap::introduction}

The self-controlled case series (SCCS) method is widely used to study the causal effect of transient exposures, such as vaccines and drugs, on acute outcomes \parencite{Weldeselassie2011, Petersen2016}. In this method, each individual is used as a comparator for themselves, so that the event rate during predefined risk periods after exposure is contrasted with the rate during the remaining observed time. Because of these intra-individual comparisons, all measured and unmeasured confounders that act multiplicatively and are constant over time are automatically adjusted for \parencite{Farrington1995, Whitaker2006, Whitaker2009}. The method has been extended in many ways \parencite{Farrington2006, GhebremichaelWeldeselassie2014, Farrington2009, Farrington2010, Farrington2011, Simpson2013, Farrington2018}. However, all of these approaches require the exact timing of all events.
\par\medskip
This requirement is often not met in practice. For example, in German health claims data, vaccinations are recorded with an exact date of administration. Diagnoses (ICD-10 codes), however, only carry an exact date in the inpatient setting. Outpatient diagnoses are assigned to a \emph{case}, which may be up to a quarter long \parencite{Czwikla2017}. More precisely, for each combination of patient and physician, the data contain a case interval per quarter that runs from the first to the last contact between the two in that quarter. These intervals can span a whole quarter or be much shorter \parencite{Pigeot2008}. Since risk windows after vaccination often last days to a few weeks, the imprecision is large relative to the window of interest. In general, such events are said to be \emph{interval-censored} \parencite{Lindsey1998}.
\par\medskip
Some simple workarounds exist, but they all have serious drawbacks. Replacing the interval by its start, midpoint or end is known to bias estimates in such data \parencite{Law1992, Lindsey1998}. Aggregating time to quarters discards information, cannot address risk windows shorter than a quarter and may also lead to bias \parencite{Sun2023}. Restricting the analysis to a subset with exactly measured events, if available, also introduces problems. For example, using only inpatient diagnoses in claims data limits the outcome to events that lead to hospitalisation, and thus changes the target estimand. The statistically appropriate alternative is to treat the event dates as interval-censored. Methods for interval-censored failure times and for recurrent events observed at discrete times are well established \parencite{Turnbull1976, Finkelstein1986, Sun2006, Gomez2009, Boggaerts2018}. To the best of our knowledge, however, no self-controlled method supports such data.
\par\medskip
In this paper we close this gap by extending the likelihood of the SCCS method to support interval-censored data. We describe the method, evaluate it in a Monte Carlo simulation study against the common workarounds, and illustrate it by analyzing openly accessible data on the safety of a measles / mumps and rubella (MMR) vaccine in children \parencite{Farrington2018, Hanf2013}.

\section{Methods}

\subsection{Setting and Assumptions}

We consider an observational cohort study with $n$ individuals, indexed by $i \in \{1, ..., n\}$. Each individual is observed for an individual-specific period $\mathcal{O}_i = (l_i, r_i]$ on a common time scale such as age or calendar time. Individual $i$ has $K_i$ events at unobserved times $T_{ij}$. Let $A_i(t)$ equal 1 while the individual is within an exposure risk period and 0 otherwise. We assume that risk periods of one individual do not overlap. We further assume that the underlying event generating process can be described as a non-homogeneous Poisson process \parencite{CifuentesAmado2015} with intensity:

\begin{equation}
	\lambda_i(t) = \delta_i \, \lambda_0(t) \, \exp\left(\beta A_i(t)\right), \qquad t \in \mathcal{O}_i.
\end{equation}

Here $\delta_i$ denotes all individual effects that are constant over time, $\lambda_0(t)$ is a baseline intensity shared by all individuals , and $\beta$ is the log of the incidence rate ratio (IRR) of the risk period. The standard SCCS likelihood can be derived by conditioning on $K_i$. Given $K_i$, the event dates are independent with density proportional to the intensity \parencite{Farrington1995}, resulting in the likelihood contribution:

\begin{equation}
	L_i(\beta) = \prod_{j=1}^{K_i} \frac{\displaystyle \lambda_0(T_{ij})\exp\left(\beta A_i(T_{ij})\right)}{\displaystyle \int_{\mathcal{O}_i} \lambda_0(t)\exp\left(\beta A_i(t)\right)\,dt}.
\end{equation}

The factor $\delta_i$ cancels, which is what makes the design self-controlled. In our setting, however, the exact event times $T_{ij}$ are not observed. We only observe intervals:

\begin{equation}
	C_{ij} = (G_{ij}, H_{ij}], \qquad j \in \{1, ..., K_i\},
\end{equation}

that contain the events of interest. We assume:

\begin{itemize}
	\item[(A1)] \emph{Disjoint intervals:} The intervals of one individual do not overlap and each contains exactly one event, so $K_i$ is the number of intervals. Overlapping intervals could be allowed if known to represent distinct events, but this is rarely knowable in claims data.
	\item[(A2)] \emph{Non-informative intervals:} The interval-generating process carries no information about $\beta$: given that the event lies in $C_{ij}$, the formation of the interval is unrelated to the event history and to the event's position within the interval. In claims data, the contacts defining the interval are not triggered by the events.
	\item[(A3)] \emph{Standard SCCS assumptions:} The multiplicative Poisson structure holds, events do not alter later exposure, and observation periods are independent of event times \parencite{Whitaker2006, Farrington2011, Etievant2026}.
\end{itemize}

If the goal is to obtain a \emph{causal} exposure effect \parencite{Hernan2020}, additional causal identifiability assumptions, such as \emph{positivity}, \emph{counterfactual consistency} and the \emph{no interference} assumption have to be met, as discussed elsewhere \parencite{Etievant2026, Perenyi2026}.

\subsection{Likelihood for Interval-Censored Events}

With interval censoring the exact event time is unknown, but we know that the event occurred \emph{somewhere} in the interval $C_{ij}$. The probability of this is the risk-weighted time inside the interval divided by the risk-weighted time of the whole observation period. Time inside the risk period count $\exp(\beta)$ times more, so an interval that overlaps the risk period is informative about $\beta$ even though the exact event time is unknown. The individual likelihood contribution can be formulated as:

\begin{equation}
	L_{i}(\beta) = \prod_{j=1}^{K_i} \frac{\displaystyle \int_{G_{ij}}^{H_{ij}} \lambda_0(t)\exp\left(\beta A_i(t)\right)\,dt}{\displaystyle \int_{\mathcal{O}_i} \lambda_0(t)\exp\left(\beta A_i(t)\right)\,dt}.
\end{equation}

Again $\delta_i$ cancels. In this likelihood, as an interval approaches a length of zero, $L_{i}(\beta)$ divided by the interval width converges to the corresponding factor of the exact-date likelihood, so the standard SCCS is a limiting case. Furthermore, intervals that cover the whole observation period or individuals without events carry no information. If some exact event times are available, they can be incorporated using the regular likelihood contribution inside the product \parencite{Sun2006}.

\subsubsection{Constant Baseline Intensity} \label{sec::ic_sccs_const}

If $\lambda_0(t)$ is constant, it cancels as well. For each event, it is thus sufficient to split the observation period according to exposure status and to whether the event may have occurred there ($y = 1$ inside $C_{ij}$, $y = 0$ outside). Let:

\begin{equation} \label{eq::durations1}
	d_{a,y}^{(ij)} = \int_{\mathcal{O}_i} I\{A_i(t) = a,\; I(t \in C_{ij}) = y\}\,dt
\end{equation}

be the length of each part. Thus $d_{0,0}$ is unexposed time outside the interval, $d_{0,1}$ unexposed time within the interval, $d_{1,0}$ exposed time outside the interval and $d_{1,1}$ exposed time within the interval. With these:

\begin{equation} \label{eq::likelihood_constant}
	L_{i}(\beta) = \prod_{j=1}^{K_i} \frac{d_{0,1}^{(ij)} + e^{\beta} d_{1,1}^{(ij)}}{\big(d_{0,1}^{(ij)} + d_{0,0}^{(ij)}\big) + e^{\beta}\big(d_{1,1}^{(ij)} + d_{1,0}^{(ij)}\big)}.
\end{equation}

Note that the denominator does not depend on $j$. It equals $u_i + e^\beta x_i$, where $u_i$ and $x_i$ are the total unexposed and exposed time of individual $i$.

\subsubsection{Time-Varying Baseline Intensity}

If the constant baseline intensity assumption is violated, the estimator given in Section~\ref{sec::ic_sccs_const} may be biased, because the time effect no longer cancels. Below we relax this assumption. First, we assume that the baseline intensity can be described as a sum of non-negative basis functions on the common time scale:

\begin{equation}
	\lambda_0(t) = \sum_{m=1}^{M} \gamma_m B_m(t), \qquad \gamma_m > 0.
\end{equation}

For a piecewise constant rate, $B_m(t)$ is the indicator of the $m$-th period $J_m = [c_{m-1}, c_m)$ of a fixed partition (for example calendar years) that covers all observation periods. For a smooth rate, $B_m(t)$ are M-spline basis functions \parencite{Ramsay1988}, as in \textcite{GhebremichaelWeldeselassie2014}. The durations defined in Equation~\ref{eq::durations1} are replaced by a weighted version,

\begin{equation}
	d_{a,y}^{(ij,m)} = \int_{\mathcal{O}_i} I\{A_i(t) = a,\; I(t \in C_{ij}) = y\}\, B_m(t)\,dt ,
\end{equation}

and the likelihood contribution becomes:

\begin{equation}
	L_{i}(\beta, \boldsymbol{\gamma}) = \prod_{j=1}^{K_i} \frac{\sum_{m}\gamma_m\big[d_{0,1}^{(ij,m)} + e^{\beta} d_{1,1}^{(ij,m)}\big]}{\sum_{m}\gamma_m\big[\big(d_{0,1}^{(ij,m)} + d_{0,0}^{(ij,m)}\big) + e^{\beta}\big(d_{1,1}^{(ij,m)} + d_{1,0}^{(ij,m)}\big)\big]}.
\end{equation}

This likelihood has the same form as Equation~\ref{eq::likelihood_constant}, but is stratified by the basis functions and weighted by the baseline coefficients. The absolute scale of $\gamma$ cancels and is not identified, so we need to fix $\gamma_1 = 1$ to allow estimation. For M-splines, the integrals of the basis functions are available in closed form through I-splines \parencite{Ramsay1988, GhebremichaelWeldeselassie2014}: the integral of $B_m(t)$ from $a$ to $b$ is $I_m(b) - I_m(a)$. Because exposure and interval membership are piecewise constant, each duration is a sum of such differences and no numerical integration is needed during estimation, making the computation feasible. As in the standard SCCS, the baseline shape is identified only when exposure timing varies across individuals relative to the time scale \parencite{Farrington2018}.

\subsubsection{Estimation and Software}

The log-likelihood is maximised numerically (for example with \texttt{optim()} in R \parencite{R}). Confidence intervals and p-values can be obtained using the Wald approach, with standard errors estimated from the inverse Hessian of the negative log-likelihood evaluated at the maximum likelihood estimates \parencite{Pawitan2001}. To facilitate the usage of this method, we developed the \texttt{icenSCCS} R package, which is freely available on GitHub (\url{https://github.com/RobinDenz1/icenSCCS}).

\subsection{Simulation Study} \label{sec:sim}

We conducted two simulation studies to investigate the finite sample properties of the proposed estimator. The first examines how the choice of baseline intensity model affects the estimation of the exposure effect from interval-censored events. The second examines robustness to different mechanisms that generate the censoring intervals.

\subsubsection{Data Generation Process}

\begin{figure}[!htb]
	\centering
	\includegraphics[width=\linewidth]{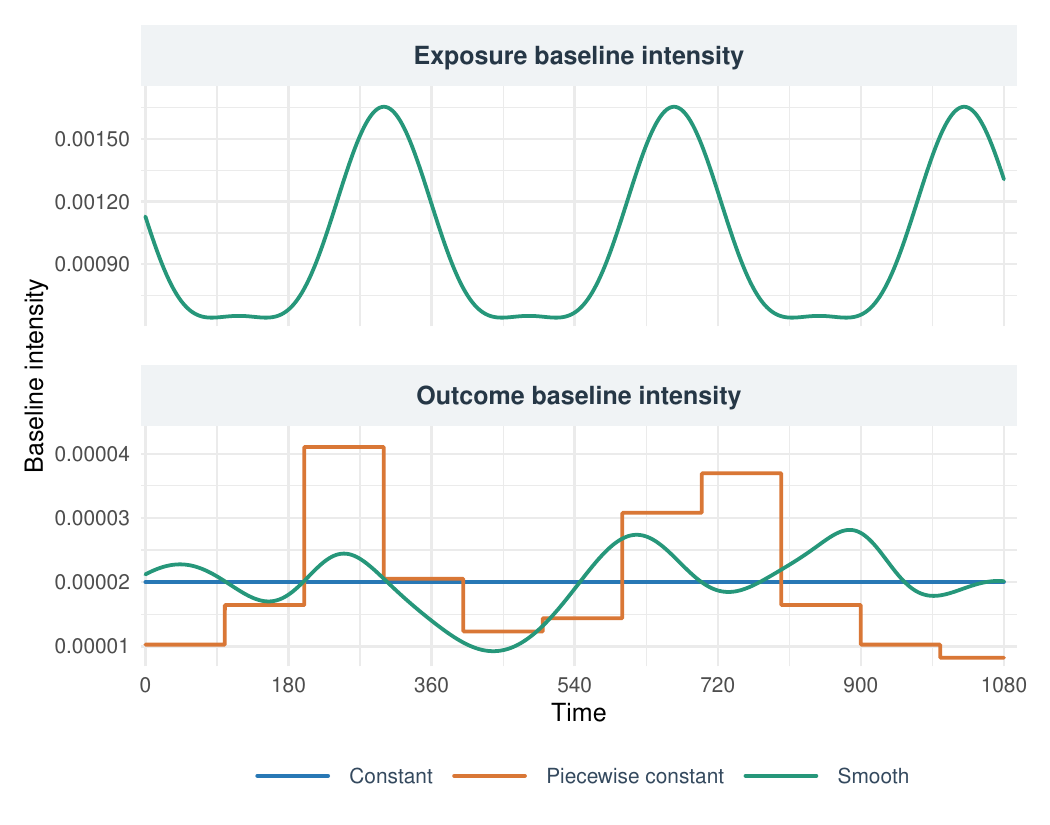}
	\caption{The exposure ($\lambda_{A0}(t)$) and outcome ($\lambda_{Y0}(t)$) baseline intensities used in the simulation studies.} 
	\label{fig::sim_basehaz}
\end{figure}

In both studies, each individual was followed for 1080 days. A time-fixed, unmeasured confounder $U_i \sim N(0,1)$ increased the intensity of exposure and of the outcome. Exposure instances were generated based on the following intensity model:

\begin{equation}
	\lambda_{Ai}(t) = \lambda_{A0}(t)\,\exp\left(\ln(3)\,U_i\right),
\end{equation}

where $\lambda_{A0}(t)$ denotes the time-dependent baseline intensity. The event intensity is similarly given by:

\begin{equation}
	\lambda_{Yi}(t) = \lambda_{Y0}(t)\,\exp\left(\ln(3)\,U_i + \beta\,A_i(t)\right),
\end{equation}

where $\lambda_{Y0}(t)$ denotes the event baseline intensity and $\beta = \ln(2.5)$ with a risk period of length 40 was used. Both the exposure and event baseline intensities used are shown in Figure~\ref{fig::sim_basehaz}. Exact event and exposure times were generated by discrete-event simulation \parencite{Gillespie1977, Denz2026}. Details are given in Appendix~\ref{appendix::sim_methods}. $\beta$ is the estimand of interest.

\subsubsection{Scenarios}

\emph{Study 1 (baseline intensities):} The outcome baseline intensity $\lambda_{Y0}(t)$ was either constant, piecewise constant or smooth (Figure~\ref{fig::sim_basehaz}). The three shapes were scaled to the same cumulative baseline intensity over the follow-up, so that they differ in shape only. Exact event times were interval-censored on a common grid of width $w \in \{30, 90, 180\}$ days. The event interval is the grid interval that contains the event.
\par\medskip
\emph{Study 2 (censoring mechanism):} Instead of a grid, events were interval-censored by individual visit schedules. The follow-up start and end were boundary points, so an event is known to lie between the visit before and the visit after it. Background visits followed a gamma renewal process (shape 4) \parencite{Cox1962}. Five scenarios were considered (see Appendix~\ref{appendix::sim_methods} for more details): \textbf{(S1)} visits independent of all other variables; \textbf{(S2)} a visit rate depending on $U$ (rate ratio 2 per unit of $U$); \textbf{(S3)} in addition, a visit about two weeks after exposure with probability 0.8; \textbf{(S4a, S4b)} in addition, a visit about two weeks after each event with probability 0.5 and 1, respectively. The mean gap between background visits was calibrated in each scenario so that the average length of the event intervals was approximately 90 days, matching the quarterly grid of Study 1.
\par\medskip
In Study 1 and S1–S3 the visit process is conditionally independent of the event process given exposures, individual-level effects and $K_i$ \parencite{Heitjan1991}, whereas in S4 the visit time depends on the event time itself, which violates this condition. In Study 2, only the smooth baseline intensity from Study 1 was used. $n$ = 50,000 individuals and 1000 repetitions were simulated in all settings and both studies.

\subsubsection{Methods} \label{sec::sim_methods}

We compared the following estimators of $\beta$:

\begin{itemize}
	\item[(i)] The SCCS with exact event times (infeasible reference) and a natural spline baseline intensity with 10 knots.
	\item[(ii)--(iv)] Same as (i), but with the event date imputed as the midpoint, the right endpoint or a uniformly random point of the censoring interval.
	\item[(v)--(vii)] The proposed interval-censored SCCS with a constant, a piecewise-constant (10 equally spaced cuts) and an M-spline baseline intensity (10 equally spaced knots, degree 3).
\end{itemize}

\subsubsection{Performance Criteria and Implementation}

For each estimator and setting we report the bias, the empirical standard error, the average model-based standard error, the coverage of the 95\% Wald confidence interval for $\beta$, and the mean squared error, together with their Monte Carlo standard errors \parencite{Morris2019}. The simulation was run in R \parencite{R} with the packages \texttt{simDAG} \parencite{Denz2026}, \texttt{SimEngine} \parencite{Kenny2025} and \texttt{icenSCCS}.

\subsection{Applied Example}

To illustrate the method on real exposure and event histories, we used the publicly available \texttt{condat} data from the R package \texttt{SCCS} \parencite{Farrington2018}, which contain febrile convulsions in children observed between 366 and 730 days of age together with ages at vaccination (ages are jittered). The exposure was MMR vaccination, with a risk period of 14 days after vaccination, similar to previous literature \parencite{Farrington1995a, Miller2007, Hanf2013} We excluded events not in (entry, exit], including events on the first observation day, leaving 2,429 convulsions in 2,198 children. These are not claims data, but exact event times are available, which provides a benchmark against which the loss from interval censoring can be quantified.
\par\medskip
We artificially induced interval censoring that mimics billing periods. The observation period was partitioned into consecutive bins of width $w \in \{7, 30, 60, 90\}$ days, and each convulsion was assumed known only up to its bin, truncated to the child's observation period. Because the bin grid is arbitrary, each analysis was repeated for all $w$ possible integer grid origins. Each censored dataset was analyzed using the proposed method and the three comparator methods described in Section~\ref{sec::sim_methods}. For better comparability, we used a constant baseline intensity for the main analysis. The benchmark was the standard SCCS with the exact times under the same model. For each $w$ and method, we report the IRR as exp of the mean $\hat{\beta}$ across grid origins, with a 95\% CI based on the root mean squared model-based SE, and the SD of the $\hat{\beta}$ across origins as a measure of discretization variability. Origin-specific values and a spline-based sensitivity analysis are given in appendix~\ref{appendix::example}.

\section{Results}

\subsection{Simulation Study 1}

\begin{figure}[!htb]
	\centering
	\includegraphics[width=\linewidth]{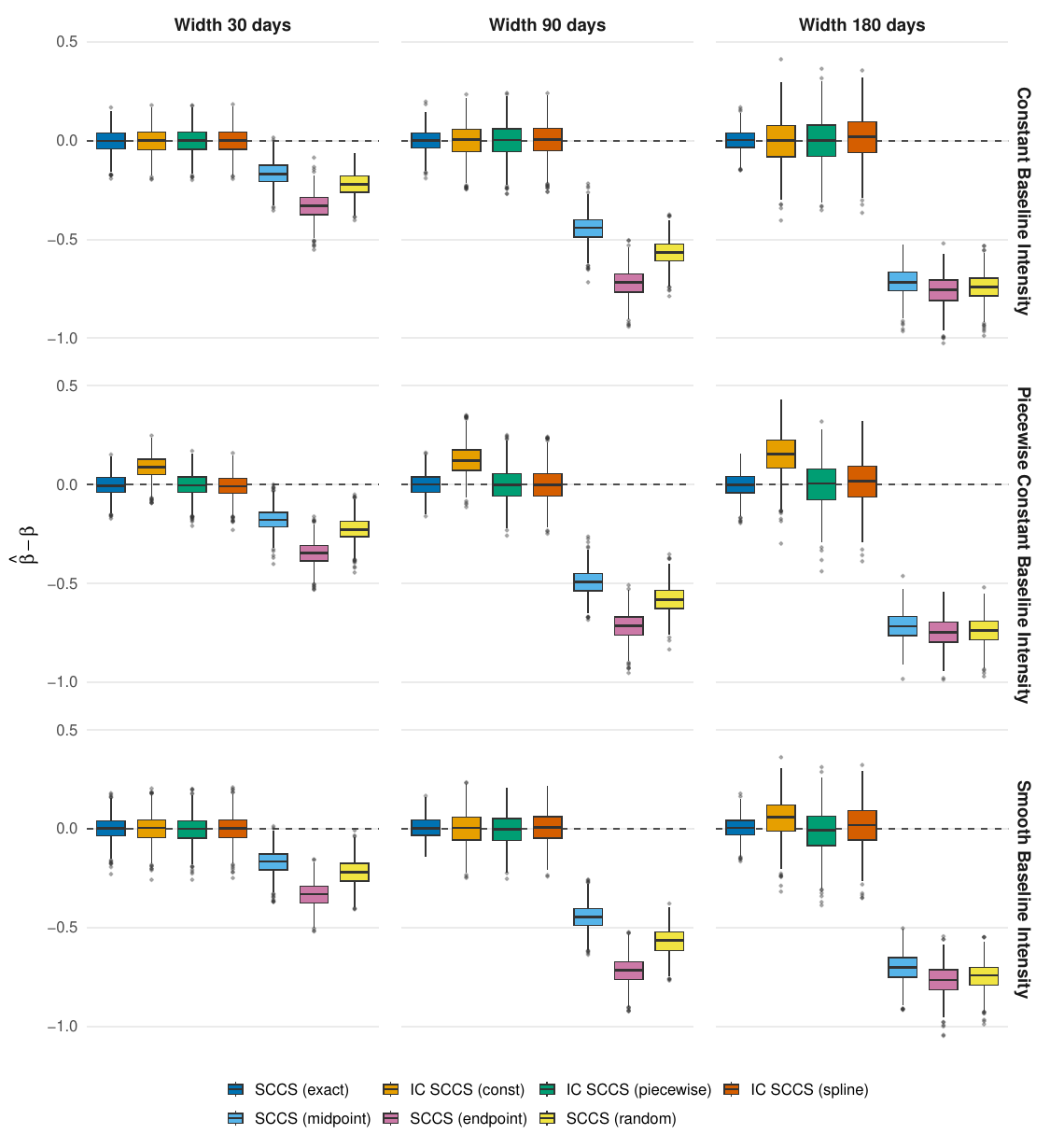}
	\caption{Boxplots of the difference between the estimated and true log IRR ($\beta$) for different widths of the censoring intervals and different true baseline intensity functions in simulation Study 1. All simulation scenarios use the same process to generate the exposure instances with a time-varying baseline intensity. 1,000 simulation repetitions with a sample size of $n = 50{,}000$ were used.}
	\label{fig::sim1}
\end{figure}

Figure~\ref{fig::sim1} shows the distribution of $\hat{\beta} - \beta$ in simulation Study 1. The exact-time SCCS was unbiased in all settings (|bias| $\leq 0.006$) with coverage between $0.945$ and $0.959$. All three naive imputation approaches underestimated the IRR in every setting, and the bias increased with the censoring width. For midpoint and random imputation it was $-0.17$ to $-0.23$ at $30$ days, $-0.45$ to $-0.58$ at $90$ days and $-0.70$ to $-0.75$ at $180$ days; right-endpoint imputation was worst. Their standard errors were close to those of the exact-time SCCS, so the bias translated directly into poor coverage (at most $0.20$ at $30$ days and $0.00$ at $90$ and $180$ days), independently of the true baseline intensity.
\par\medskip
The interval-censored SCCS with a constant baseline intensity was unbiased when the true intensity was constant (|bias| $\leq 0.004$). Under a smooth intensity function it was approximately unbiased at $30$ and $90$ days (|bias| $\leq 0.001$) and slightly biased at $180$ days ($0.053$). Under the piecewise-constant intensity it overestimated the effect at every width and coverage fell to $0.64-0.69$. The versions with a piecewise-constant or M-spline baseline intensity were approximately unbiased in all nine settings (|bias| $\leq 0.019$), including when their form differed from the true intensity, with coverage between $0.928$ and $0.964$ and model-based standard errors close to the empirical ones. Relative to the exact-time SCCS, the empirical standard error of these two estimators was larger by about $3-10$\% at $30$ days, $40$\% at $90$ days and $80-100$\% at $180$ days. More detailed tables are given in appendix~\ref{appendix::sim_results}.

\subsection{Simulation Study 2}

\begin{figure}[!htb]
	\centering
	\includegraphics[width=\linewidth]{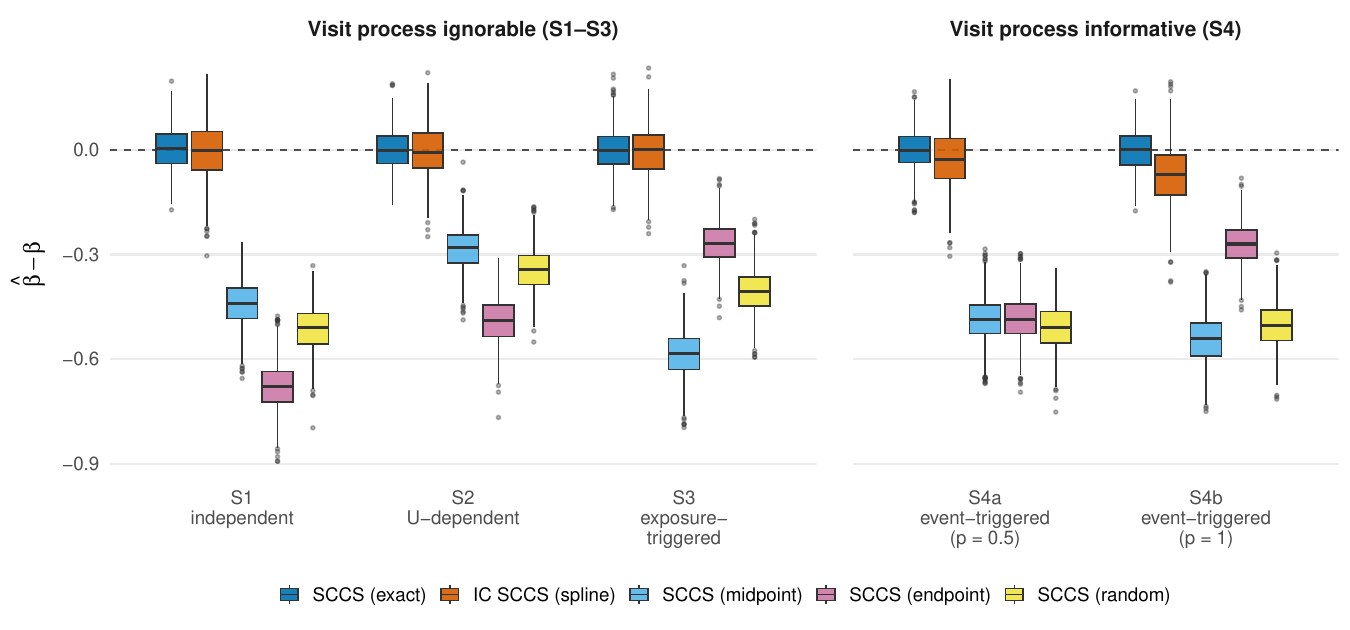}
	\caption{Boxplots of the difference between the estimated and true log IRRs ($\beta$) under different interval-censoring processes in simulation Study 2. All simulation scenarios use the same process to generate the exposure instances with a time-varying baseline intensity. 1,000 simulation repetitions with a sample size of $n = 50{,}000$ were used.}
	\label{fig::sim2}
\end{figure}

Figure~\ref{fig::sim2} shows the results for the second simulation study. Again, the exact-time SCCS was unbiased (|bias| $\leq 0.004$). The interval-censored SCCS was approximately unbiased when the visit process was independent of the data (S1: $-0.005$), depended on $U$ (S2: $-0.003$) or on exposure (S3: $-0.001$), with coverage between $0.933$ and $0.947$. When visits were triggered by events, a negative bias appeared that grew with the probability of a triggered visit. The bias is small compared with the bias of imputation, but nevertheless clearly visible. The empirical standard error of the proposed estimator was $0.072-0.084$ across scenarios, about $20-40$\% higher than that of the exact-time SCCS ($0.056-0.06$). Again, all three naive imputation approaches were biased in every scenario.

\subsection{Applied Example}

With exact event times, the IRR in the 14 days after MMR vaccination was $1.96$ (95\% CI $[1.68, 2.28]$). Table~\ref{tab::applied_example} shows the results under interval censoring. For $w = 7$ days, which is shorter than the risk period, all methods except endpoint imputation were close to the benchmark. As $w$ increased beyond the risk period, the three imputation methods were increasingly biased towards or beyond the null, whereas the likelihood estimate remained close to the benchmark, at the cost of wider CIs. Further results are given in appendix~\ref{appendix::example}

\begin{table}[!htb]
	\centering
	\begin{tabular}{llcc}
		\toprule
		$w$ & Method & $\exp(\hat{\beta})$ [95\% CI] & SD($\hat{\beta}$) \\
		\midrule
		\multirow{4}{*}{$7$} & IC SCCS & 1.982 [1.689, 2.325] & 0.006\\
		& SCCS (midpoint) & 1.924 [1.647, 2.249] & 0.012\\
		& SCCS (endpoint) & 1.693 [1.437, 1.996] & 0.034\\
		& SCCS (random) & 1.901 [1.626, 2.223] & 0.029\\
		\midrule
		\multirow{4}{*}{$30$} & IC SCCS & 1.731 [1.373, 2.182] & 0.072\\
		& SCCS (midpoint) & 1.342 [1.119, 1.611] & 0.073\\
		& SCCS (endpoint) & 0.820 [0.653, 1.028] & 0.113\\
		& SCCS (random) & 1.276 [1.060, 1.536] & 0.079\\
		\midrule
		\multirow{4}{*}{$60$} & IC SCCS & 1.819 [1.362, 2.429] & 0.076\\
		& SCCS (midpoint) & 1.182 [0.974, 1.435] & 0.114\\
		& SCCS (endpoint) & 0.729 [0.573, 0.928] & 0.146\\
		& SCCS (random) & 1.160 [0.956, 1.407] & 0.092\\
		\midrule
		\multirow{4}{*}{$90$} & IC SCCS & 2.023 [1.472, 2.782] & 0.203\\
		& SCCS (midpoint) & 1.154 [0.948, 1.406] & 0.133\\
		& SCCS (endpoint) & 0.636 [0.492, 0.823] & 0.117\\
		& SCCS (random) & 1.141 [0.939, 1.386] & 0.096\\		
		\bottomrule
	\end{tabular}
	\caption{Average IRR ($\exp(\hat{\beta})$), associated 95\% CI and the standard deviation of the estimates over all $w$ artificial censoring grid origins ($\operatorname{SD}(\hat{\beta})$) for different censoring widths $w$ and for all considered methods in the applied example. All estimates were rounded to the third decimal place}
	\label{tab::applied_example}
\end{table}

\FloatBarrier
\clearpage

\section{Conclusions}

We extended the SCCS method to support interval-censored events that are known only to have occurred within an interval, as is the case for outpatient diagnoses in health claims data. In simulations, the resulting likelihood estimator recovered the exposure effect whenever the baseline intensity was modelled adequately. Methods that impute a single event time and then use standard SCCS software were biased in every setting, consistent with the existing literature \parencite{Law1992}.
\par\medskip
Imputation treats imputed event times as exact, which causes several problems. When the censoring interval only partially overlaps an exposure risk period, an event may be attributed to the risk period although it occurred in the control period, or vice versa. When the baseline intensity is not constant, imputation distorts time trends. Single imputation also underestimates uncertainty \parencite{vanBuuren2012}. In the range of widths we studied, finer intervals did not remove the bias, so a small width does not make imputation safe. Multiple imputation would require an imputation model consistent with the SCCS, which is essentially the likelihood we use directly.
\par\medskip
As in the classic SCCS with exact event times \parencite{Whitaker2006, Farrington2006}, inadequate modelling of the baseline intensity biases the exposure effect when exposure timing is related to it \parencite{Omiya2026, Denz2026b}. We found the same for interval-censored data: a constant baseline was biased when the true intensity varied over time, whereas piecewise-constant and spline models worked well, even when their form differed from the true intensity. We therefore recommend using a flexible baseline intensity, with the number of cut points or knots varied in a sensitivity analysis. One caveat is specific to interval censoring: the likelihood sees the baseline intensity only through its integral over each event interval, so features finer than the interval width are weakly identified.
\par\medskip
The loss of efficiency was modest but grew with the censoring width. With extreme censoring widths, the estimation may become unreliable due to a lack of information and numerical convergence problems, particularly if the baseline intensity is modeled flexibly. The estimator also requires non-informative intervals, that is, coarsening at random \parencite{Heitjan1991}. In our visit-process scenarios it remained unbiased when visits depended on time-fixed unmeasured characteristics or exposure, and was biased only when the event itself triggered a visit. When intervals are formed by visits, as in some registries, claims data or surveys, the independence assumption thus deserves scrutiny. If it is plausible that the assumption is violated, a practical remedy is to use the proposed method with quarter-based intervals rather than individual case intervals, because those are independent of the event and therefore ignorable by design.
\par\medskip
This study has several limitations. We assumed exact exposure times, which is realistic for vaccinations and dispensed drugs but not for exposures defined by diagnoses. The simulations used a rare outcome, a single time-fixed confounder and a correctly specified family of baseline models. We did not study how to choose the number or location of knots automatically and did not analyze claims data. Additionally, the usual restrictive SCCS assumptions are required. Extensions for event-dependent exposures or observation periods exist for exact times \parencite{Farrington2009, Farrington2011}; combining them with the interval-censored likelihood is an open problem.

\section*{Author Contributions}

RD conceived and designed the study, developed the methodology, conducted the simulations and applied data analysis, interpreted the results, and drafted the manuscript. NT contributed to the conceptualization and methodological development of the study, provided scientific guidance throughout the research process, and contributed to the interpretation of the results. NT also provided critical feedback on the manuscript and contributed to its intellectual content. RD revised and finalized the manuscript. Both authors read and approved the final manuscript.

\section*{Acknowledgements}

We would like to thank all participants of the Autumn Workshop 2026, held in Mainz at the Institute of Medical Biostatistics, Epidemiology and Informatics of the University Medical Center Mainz, for helpful questions and discussions on the contents of this paper. Additionally, we would like to thank all members of the Department of Medical Informatics, Biometry and Epidemiology of the Ruhr-University Bochum for the same reason. Multiple large language models were used in the creation of this manuscript. Both ChatGPT (GPT 6) and Claude (Sonnet 5.5) were used to draft and edit the manuscript. Both were also used in the development of the \texttt{icenSCCS} R package and parts of the R code used for the simulation study. All outputs of either model were critically reviewed and further revised by the authors, who take full responsibility for all contents of this paper.

\section*{Funding}

The authors have nothing to report.

\section*{Ethics Statement}

The analyses used only simulated or freely accessible data and did not involve new collection of individual participant data. Ethics approval was therefore not required.

\section*{Conflicts of Interest}

The authors declare no conflicts of interest.

\section*{Data Availability Statement}

The \texttt{condat} data used for the applied example is freely available as part of the \texttt{SCCS} R package \parencite{Farrington2018}. All R code used for the simulation study is additionally available as part of the online appendix of this article.

\printbibliography

\newpage

\appendix

\section{Further Details on the Data Generation Process in the Simulations} \label{appendix::sim_methods}

\subsection{Overview}

Both simulation studies share the same population, exposure process and event process. They differ only in how the exact event times are turned into censoring intervals. Each repetition has four steps.

\begin{enumerate}
	\item Draw the time-fixed confounder $U_i$ for every individual.
	\item Generate exact exposure and event times for every individual.
	\item Keep only the cases, that is, individuals with at least one event. Non-cases do not contribute to the SCCS likelihood.
	\item Convert the exact event times into intervals $C_{ij} = (G_{ij},H_{ij}]$ with the mechanism of the respective study (Section~\ref{appendix::sim_methods_1} for Study 1, Section~\ref{appendix::sim_methods_2} for Study 2).
\end{enumerate}

Because the SCCS conditions on $K_i$, step 3 does not affect the validity of the method. It only reduces computation. For the same reason, visits (Study 2) are generated only for cases. Visit processes are independent across individuals, so this gives the same distribution as generating visits for everyone and discarding non-cases afterwards. Throughout, $\tau = 1080$ days is the common length of follow-up, so $\mathcal{O}_i=(0,\tau]$ for all $i$. The index $j \in \{1,\dots,K_i\}$ numbers the events of individual $i$.

\subsection{Population, Exposure and Event Process (Studies 1 and 2)} 

The only confounder is the time-fixed $U_i \overset{iid}{\sim} N(0,1)$. It is never used in the analysis. Exposure onsets $S_{i1}  < S_{i2} < \dots$ are generated from the hazard:

\begin{equation}
	\lambda_{A,i}(t)=\lambda_{A0}(t)\exp\{\ln(3)\,U_i\},
\end{equation}

where $\lambda_{A0}(t)$ is the smooth, seasonal baseline defined as:

\begin{equation}
	\lambda_{A0}(t)=\frac{0.001}{\bar g}\,g(t),
\end{equation}

with:

\begin{equation}
	g(t)=1+0.50\cos\varphi(t)+0.15\cos\{2\varphi(t)\},
\end{equation}

and:

\begin{equation}
	\varphi(t)=\frac{2\pi\,(t-300)}{365}.
\end{equation}

The constant $\bar{g} = \frac{1}{1080} \int_{0}^{1080} g(t) dt = 0.9970182$ ensures that the average baseline intensity over follow-up is exactly 0.001 per day. It is shown visually in Figure~\ref{fig::sim_basehaz}. Each onset at time $S_{ik}$ starts a risk period $(S_{ik},S_{ik}+40]$, during which $A_i(t)=1$. Overlapping exposures were prevented by setting the exposure probability to 0 during an active risk period.
\par\medskip
Event times $T_{i1}<T_{i2}<\dots$ are generated from:

\begin{equation}
	\lambda_{Y,i}(t) = \lambda_{Y0}(t)\exp\{\ln(3)\,U_i+\beta A_i(t)\},\qquad \beta=\ln(2.5),
\end{equation}

where $\lambda_{Y0}(t)$ is the constant, piecewise constant or smooth baseline of Figure~\ref{fig::sim_basehaz}. All three shapes have the same cumulative baseline intensity over follow-up and thus differ only in their shape. The constant baseline intensity is defined as:

\begin{equation}
	\lambda_{Y0}^{\text{const}}(t)=2\times10^{-5}.
\end{equation}

The piecewise constant one is defined by dividing follow-up into eleven pieces $J_m = [c_{m-1}, c_m]$ with $c_m = 100m$ for $m \in \{1, ..., 10\}$ and a last piece $J_{11} = [1000, 1080]$. On each piece the event intensity is:

\begin{equation}
	\lambda_{Y0}^{\text{pw}}(t)=\sum_{m=1}^{11}\eta_m\,I\{t\in J_m\},\qquad \eta_m=\rho\,\tilde\eta_m,\qquad \rho=\frac{0.0216}{\sum_{m}\tilde\eta_m\,|J_m|}.
\end{equation}

The exact values used for the pieces are given in table~\ref{tab::piecewise}.

\begin{table}[ht]
	\centering
	\begin{tabular}{clcc}
		\toprule
		Piece $m$ & Interval $J_m$ & $\tilde\eta_m \,(\times 10^{-6})$ & $\eta_m \,(\times 10^{-6})$ \\
		\midrule
		1  & $[0,100)$ & 5  & 10.27 \\
		2  & $[100,200)$ & 8  & 16.43 \\
		3  & $[200,300)$ & 20 & 41.06 \\
		4  & $[300,400)$ & 10 & 20.53 \\
		5  & $[400,500)$ & 6  & 12.32 \\
		6  & $[500,600)$ & 7  & 14.37 \\
		7  & $[600,700)$ & 15 & 30.80 \\
		8  & $[700,800)$ & 18 & 36.96 \\
		9  & $[800,900)$ & 8  & 16.43 \\
		10 & $[900,1000)$ & 5  & 10.27 \\
		11 & $[1000,1080]$ & 4  & 8.21  \\
		\bottomrule
	\end{tabular}
	\caption{Piecewise constant outcome baseline intensity. $\tilde\eta_m$ are the unscaled levels and $\eta_m=\rho\,\tilde\eta_m$ the levels after scaling to a cumulative baseline intensity of $0.0216$ ($\rho \approx 2.053$). All intensities are given per day and multiplied by $10^{6}$.}
	\label{tab::piecewise}
\end{table}

The smooth intensity is a constant multiple of a shape function made of two oscillations and three localised peaks:

\begin{equation}
	\lambda_{Y0}^{\text{sm}}(t)=\theta\,s(t),\qquad \theta=\frac{0.0216}{\int_0^{1080}s(u)\,du}=1.6067\times10^{-5},$$
	$$s(t)=1+0.25\cos\!\Big(\frac{2\pi t}{900}\Big)+0.18\sin\!\Big(\frac{2\pi t}{260}+0.4\Big)+\sum_{m=1}^{3}a_m\exp\!\Big\{-\frac{(t-\mu_m)^2}{2\sigma_m^2}\Big\},
\end{equation}

with peak heights $(a_1,a_2,a_3)=(0.55,0.75,0.50)$, locations $(\mu_1,\mu_2,\mu_3)=(240,630,900)$ and widths $(\sigma_1,\sigma_2,\sigma_3)=(45,60,40)$ days. Study 2 uses the smooth baseline.
\par\medskip
In all scenarios, events are recurrent and the current event intensity does not depend on earlier events. The exposure and event intensities depend on each other only through the shared confounder $U_i$. Conditional on $U_i$, exposure and event processes are independent. In particular, events do not influence later exposure. This is the SCCS assumption (A3). Exact times were generated by discrete-event simulation with the \texttt{simDAG} package \parencite{Denz2026} in continuous time. The true target is $\beta=\ln(2.5)$ in all settings.

\subsection{Study 1: Grid Censoring} \label{appendix::sim_methods_1}

For a width $w \in \{30,90,180\}$, the follow-up is partitioned into the intervals:

\begin{equation}
	(0,w], (w,2w], \dots,(\tau-w, \tau].
\end{equation}

All three widths divide 1080 exactly (36, 12 and 6 intervals), so no interval is truncated. The censoring interval of an event is the grid cell that contains it:

\begin{equation}
	C_{ij}=\big(w\lceil T_{ij}/w\rceil - w,\; w\lceil T_{ij}/w\rceil\big].
\end{equation}

The grid is the same for all individuals and does not depend on any data. It is therefore trivially independent of the event process, which corresponds to billing quarters in claims data. Events in the same cell share one interval. In all analyses, these were still treated as distinct events, though this is extremely unlikely to occur due to the low event rates.

\subsection{Study 2: Visit-Based Censoring} \label{appendix::sim_methods_2}

In Study 2 the event time is only known to lie between the last visit before and the first visit after the event. This mimics data where information on events is collected at contacts with the health care system.

\subsubsection{From Visits to Intervals} \label{appendix::from_visits_to_int}

Let $V_{i1}<\dots<V_{iN_i}$ be the visit times of individual $i$ in $(0,\tau)$, and add the boundary points $V_{i0}=0$ and $V_{i,N_i+1}=\tau$. For an event at time $T_{ij}$ the censoring interval is:

\begin{equation}
	C_{ij}=(G_{ij},H_{ij}],\quad G_{ij}=\max\{V_{ik}: V_{ik}<T_{ij}\},\quad H_{ij}=\min\{V_{ik}: V_{ik}\ge T_{ij}\},
\end{equation}

where the maximum and minimum range over the visits and boundary points. Individuals without any visit have $N_i=0$ and therefore the whole follow-up $(0,\tau]$ as the interval. Such intervals carry no information.

\subsubsection{Background Visits}

Background visits form a gamma renewal process. The gaps $\Delta_{i1},\Delta_{i2},\dots$ between consecutive visits are independent and:

\begin{equation}
	\Delta_{ik}\sim \text{Gamma}\big(\text{shape}=\kappa,\ \text{rate}=\kappa\, m_i/\mu\big),\qquad \kappa=4,\quad m_i=\exp(\gamma U_i).
\end{equation}

The visit times are the cumulative sums $B_{ik}=\sum_{l\le k}\Delta_{il}$. The first gap is measured from the start of follow-up ($t=0$), so the process is an ordinary renewal process and not one in equilibrium. The mean gap of individual $i$ is $\mu/m_i$ and its coefficient of variation is $1/\sqrt{\kappa}=0.5$. Visits are therefore more regular than a Poisson process, which would have shape 1.
\par\medskip
The parameter $\gamma$ controls how strongly the visit rate depends on the confounder. For $\gamma = \ln(2)$, a one-unit increase in $U_i$ doubles the visit rate. The parameter $\mu$ is the mean gap at $U_i=0$. It is calibrated per scenario (see Section A.4.4). For implementation, $\lceil 2\tau m_i/\mu\rceil+10$ gaps are drawn per individual, which is far more than needed to cover $(0,\tau)$. The probability that this truncates the process is negligible. Visits after $\tau$ are discarded.

\subsubsection{Triggered Visits and the Five Scenarios}

Two additional visit types can be added to the background process. The first are exposure-triggered visits. After each exposure onset $S_{ik}$, a visit occurs with probability $p_A$ at time $S_{ik}+D$. The second are event-triggered visits. After each event $T_{ij}$, a visit occurs with probability $p_E$ at time $T_{ij}+D$. The delays $D$ are drawn independently from an exponential distribution with mean 14 days. ``About two weeks'' therefore means a mean of 14 days. A triggered visit can happen much earlier or later, and about 37\% of the delays exceed 14 days. Triggered visits falling after $\tau$ are discarded, as are duplicated visit times. The full visit set is the union of all three types restricted to $(0,\tau)$.

\begin{table}[!htb]
	\centering
	\begin{tabular}{llcccc}
		\toprule
		Scenario & Visit process & $\gamma$ & $p_A$ & $p_E$ & $\mu$ \\
		\midrule
		S1 & independent of everything & 0 & 0 & 0 & 72 \\
		S2 & rate depends on $U_i$ & $\ln(2)$ & 0 & 0 & 120 \\
		S3 & S2 + visit after exposure & $\ln(2)$ & 0.8 & 0 & 72 \\
		S4a & S3 + visit after event & $\ln(2)$ & 0.8 & 0.5 & 93.6 \\
		S4b & S3 + visit after every event & $\ln(2)$ & 0.8 & 1 & 133 \\
		\bottomrule
	\end{tabular}
	\caption{A summary of the parameters used in each simulation scenario.}
\end{table}

\subsubsection{Calibration of the Mean Gap}

Adding triggered visits increases the total number of visits. To keep the scenarios comparable, $\mu$ was chosen separately in each scenario so that the mean length of the event intervals, $\text{mean}(H_{ij}-G_{ij})$ over all events of all cases, is approximately 90 days. This matches the quarterly grid of Study 1. The calibrated $\mu$ is not the target interval length. An interval that contains a given event is length-biased: for a stationary renewal process with gap mean $\mu$ and shape $\kappa$, the expected length of the gap covering a fixed time point is:

\begin{equation}
	\frac{E[\Delta^2]}{E[\Delta]}=\mu\Big(1+\frac1\kappa\Big)=1.25\,\mu.
\end{equation}

For $\kappa = 4$, a mean interval length of 90 days therefore requires $\mu$ of roughly $72$ days in S1. Truncation at the boundaries pushes this slightly upwards. Cases also tend to have higher $U_i$ (they are selected by the event hazard), which shortens their intervals in S2–S4. Values for $\mu$ in scenarios S4a and S4b were chosen numerically. Since the goal is just to keep the simulation scenarios comparable and not to achieve exact equalities, these heuristic approaches are sufficient.

\subsubsection{Case Selection and Multiple Events per Interval}

Only individuals with $K_i\ge1$ events are retained. Their intervals are computed as in \ref{appendix::from_visits_to_int}. If two or more events of one individual fall between the same two consecutive visits, they have identical intervals. In the data set, such duplicates are retained, as in simulation Study 1. Again, due to the rarity of the events, this has a negligible impact on the results.

\subsection{Why the Scenarios are, or are not, Ignorable}

Let $\mathcal F_i=(U_i,\{S_{ik}\})$ denote the time-fixed confounder and the exposure history of individual $i$. The proposed likelihood is valid if, given $\mathcal F_i$ and $K_i$, the way the intervals are formed carries no information about where in an interval the events lie. This is the coarsening-at-random condition of \textcite{Heitjan1991} and our assumption (A2). Formally, we need $V_i$ to be conditionally independent of $(T_{i1},\dots,T_{iK_i})$ given $\mathcal F_i$ and $K_i$.

\begin{itemize}
	\item[\textbf{S1}] The visit process is independent of everything.
	\item[\textbf{S2}] The visit process depends on $U_i$, but $U_i$ is time-fixed. Given $U_i$, the visits are independent of the event times. The factor $\exp(\ln(3)U_i)$ in the event intensity is absorbed by $\delta_i$ and cancels in the likelihood.
	\item[\textbf{S3}] The visit process also depends on the exposure onsets. The SCCS conditions on the exposure history, so $S_{ik}$ is part of $\mathcal F_i$. Visits cluster after exposure, which shortens intervals around the risk period, but they still do not depend on the event times.
	\item[\textbf{S4}] Triggered visits are placed relative to the event times, so $V_i$ depends on $T_{ij}$ directly. The condition fails. When $p_E=1$, the right endpoint $H_{ij}$ lies at most a short random delay after the event (unless a background visit comes first). The position of the event inside its interval then follows approximately $\lambda_i(t)\,f_D(H_{ij}-t)$ and not $\lambda_i(t)$, where $f_D$ is the density of the delay. The likelihood ignores this extra factor.
\end{itemize}

S4a and S4b thus quantify the cost of violating (A2) at two strengths of the violation.

\newpage

\section{Simulation Performance Statistics} \label{appendix::sim_performance}

Multiple statistics were calculated to quantify the performance of the considered methods in the conducted simulation studies. Let $R$ define the number of simulation repetitions and $\theta$ the parameter of interest. The average bias is then defined as:

\begin{equation}
	\operatorname{Bias}(\hat{\theta}) = \frac{1}{R} \sum_{r = 1}^{R} \left(\hat{\theta}_r - \theta\right).
\end{equation}

The empirical standard error (ESE), which measures the variability of the parameter estimates across simulation replications, is defined as:

\begin{equation}
	\operatorname{ESE}(\hat{\theta}) = \sqrt{\frac{1}{R - 1} \sum_{r = 1}^R \left(\hat{\theta} - \bar{\hat{\theta}}\right)^2},
\end{equation}

where:

\begin{equation}
	\bar{\hat{\theta}} = \frac{1}{R} \sum_{r = 1}^{R} \hat{\theta}_r.
\end{equation}

The average model based standard error (ASE) is defined as the average of the standard errors estimated by the statistical model ($\hat{SE}$):

\begin{equation}
	\operatorname{ASE}(\hat{\theta}) = \frac{1}{R} \sum_{r = 1}^{R} \hat{SE}_r.
\end{equation}

Confidence interval coverage measures the proportion of simulation replications in which the calculated 95\% confidence interval contains the true parameter value:

\begin{equation}
	\operatorname{Coverage}_{95\%} = \frac{1}{R} \sum_{r = 1}^{R} I(\hat{\theta}_r - 1.96 \hat{SE}_r \leq \theta \leq \hat{\theta}_r + 1.96 \hat{SE}_r).
\end{equation}

The mean squared error (MSE) is defined as:

\begin{equation}
	\operatorname{MSE}(\hat{\theta}) = \frac{1}{R} \sum_{r = 1}^{R} (\hat{\theta}_r - \theta)^2.
\end{equation}

For all of these values, we additionally calculated their associated Monte Carlo standard errors (MCSE), which quantifies the simulation uncertainty associated with a performance statistic. If we define a performance statistic as:

\begin{equation}
	\hat{\phi} = \frac{1}{R} \sum_{r = 1}^{R} \phi_r,
\end{equation}

its MCSE is calculated as:

\begin{equation}
	\operatorname{MCSE}(\hat{\phi}) = \sqrt{\frac{1}{R(R-1)} \sum_{r = 1}^{R} (\phi_r - \bar{\phi})^2}
\end{equation}

where

\begin{equation}
	\bar{\phi} = \frac{1}{R} \sum_{r = 1}^{R} \phi_r.
\end{equation}

Finally, we also calculated the number of simulation runs in which either the 95\% CI interval or the estimated model standard error was infinite as $n_{NA}$. Both the coverage and ASE are calculated for finite estimates only. The number of infinite or missing point estimate is not shown, because it is zero in all scenarios, including the additional simulations given in the appendix.

\newpage

\section{Further Simulation Results} \label{appendix::sim_results}

\subsection{Overview}

This appendix gives additional results for the two main simulation studies reported in the main text, including average bias, mean-squared error (MSE) and 95\% confidence interval (CI) coverage, amongst others (Sections~\ref{appendix::sim_results_study1} and \ref{appendix::sim_results_study2}). Additionally, we repeated simulation study 1 with a smaller sample size of $n = 20{,}000$ (Section~\ref{appendix::sim_results_n20000}) and without any exposure effect (Section~\ref{appendix::sim_results_irr1}) and report the same results as for the main simulation study.

\subsection{Simulation Study 1} \label{appendix::sim_results_study1}

Table~\ref{tab::sim1_bias} shows the values of various performance statistics for simulation study 1. In this simulation, as well as in simulation Study 2, the average number of total observed events was 2,242.11, with 2,071.64 individuals experiencing at least one event on average. Among these the average number of total observed exposure episodes was 5,250.37, with 1,777.15 individuals experiencing at least one exposure episode on average. The effective sample size is the number of individuals with at least one event, because only those contribute to the likelihood.

\clearpage
\newpage

{\fontsize{8}{9}\selectfont
\begin{longtable}{rlllllllr}
	\toprule
	$w$ & Method & Baseline & Bias & ESE & ASE & Coverage & MSE & $n_{NA}$\\
	\midrule
	30 & SCCS (exact) & constant & -0.002 [0.002] & 0.058 [0.001] & 0.057 [0.000] & 0.946 [0.007] & 0.003 [0.000] & 0\\
	30 & SCCS (exact) & piecewise & -0.002 [0.002] & 0.054 [0.001] & 0.056 [0.000] & 0.953 [0.007] & 0.003 [0.000] & 0\\
	30 & SCCS (exact) & smooth & 0.001 [0.002] & 0.059 [0.001] & 0.057 [0.000] & 0.948 [0.007] & 0.003 [0.000] & 0\\
	30 & IC SCCS (const) & constant & 0.000 [0.002] & 0.063 [0.001] & 0.063 [0.000] & 0.956 [0.006] & 0.004 [0.000] & 0\\
	30 & IC SCCS (const) & piecewise & 0.089 [0.002] & 0.059 [0.001] & 0.062 [0.000] & 0.694 [0.015] & 0.011 [0.000] & 0\\
	30 & IC SCCS (const) & smooth & 0.001 [0.002] & 0.067 [0.002] & 0.063 [0.000] & 0.935 [0.008] & 0.004 [0.000] & 0\\
	30 & IC SCCS (piecewise) & constant & 0.000 [0.002] & 0.064 [0.001] & 0.064 [0.000] & 0.953 [0.007] & 0.004 [0.000] & 0\\
	30 & IC SCCS (piecewise) & piecewise & -0.001 [0.002] & 0.061 [0.001] & 0.063 [0.000] & 0.948 [0.007] & 0.004 [0.000] & 0\\
	30 & IC SCCS (piecewise) & smooth & -0.003 [0.002] & 0.068 [0.002] & 0.064 [0.000] & 0.940 [0.008] & 0.005 [0.000] & 0\\
	30 & IC SCCS (spline) & constant & 0.000 [0.002] & 0.064 [0.001] & 0.064 [0.000] & 0.959 [0.006] & 0.004 [0.000] & 0\\
	30 & IC SCCS (spline) & piecewise & -0.006 [0.002] & 0.061 [0.001] & 0.064 [0.000] & 0.951 [0.007] & 0.004 [0.000] & 12\\
	30 & IC SCCS (spline) & smooth & 0.000 [0.002] & 0.068 [0.002] & 0.064 [0.000] & 0.940 [0.008] & 0.005 [0.000] & 0\\
	30 & SCCS (midpoint) & constant & -0.168 [0.002] & 0.058 [0.001] & 0.060 [0.000] & 0.194 [0.013] & 0.032 [0.001] & 0\\
	30 & SCCS (midpoint) & piecewise & -0.177 [0.002] & 0.058 [0.001] & 0.059 [0.000] & 0.139 [0.011] & 0.035 [0.001] & 0\\
	30 & SCCS (midpoint) & smooth & -0.168 [0.002] & 0.062 [0.001] & 0.060 [0.000] & 0.204 [0.013] & 0.032 [0.001] & 0\\
	30 & SCCS (endpoint) & constant & -0.334 [0.002] & 0.062 [0.001] & 0.062 [0.000] & 0.001 [0.001] & 0.115 [0.001] & 0\\
	30 & SCCS (endpoint) & piecewise & -0.346 [0.002] & 0.060 [0.001] & 0.061 [0.000] & 0.000 [0.000] & 0.123 [0.001] & 0\\
	30 & SCCS (endpoint) & smooth & -0.333 [0.002] & 0.064 [0.001] & 0.062 [0.000] & 0.000 [0.000] & 0.115 [0.001] & 0\\
	30 & SCCS (random) & constant & -0.222 [0.002] & 0.060 [0.001] & 0.060 [0.000] & 0.034 [0.006] & 0.053 [0.001] & 0\\
	30 & SCCS (random) & piecewise & -0.226 [0.002] & 0.060 [0.001] & 0.059 [0.000] & 0.032 [0.006] & 0.055 [0.001] & 0\\
	30 & SCCS (random) & smooth & -0.222 [0.002] & 0.065 [0.001] & 0.060 [0.000] & 0.046 [0.007] & 0.053 [0.001] & 0\\
	90 & SCCS (exact) & constant & 0.000 [0.002] & 0.057 [0.001] & 0.057 [0.000] & 0.950 [0.007] & 0.003 [0.000] & 0\\
	90 & SCCS (exact) & piecewise & -0.001 [0.002] & 0.055 [0.001] & 0.056 [0.000] & 0.959 [0.006] & 0.003 [0.000] & 0\\
	90 & SCCS (exact) & smooth & 0.006 [0.002] & 0.056 [0.001] & 0.057 [0.000] & 0.958 [0.006] & 0.003 [0.000] & 0\\
	90 & IC SCCS (const) & constant & 0.001 [0.003] & 0.081 [0.002] & 0.082 [0.000] & 0.954 [0.007] & 0.007 [0.000] & 0\\
	90 & IC SCCS (const) & piecewise & 0.124 [0.002] & 0.078 [0.002] & 0.078 [0.000] & 0.640 [0.015] & 0.021 [0.001] & 0\\
	90 & IC SCCS (const) & smooth & 0.001 [0.003] & 0.080 [0.002] & 0.082 [0.000] & 0.961 [0.006] & 0.006 [0.000] & 0\\
	90 & IC SCCS (piecewise) & constant & 0.001 [0.003] & 0.084 [0.002] & 0.083 [0.000] & 0.944 [0.007] & 0.007 [0.000] & 0\\
	90 & IC SCCS (piecewise) & piecewise & 0.001 [0.003] & 0.083 [0.002] & 0.082 [0.000] & 0.945 [0.007] & 0.007 [0.000] & 0\\
	90 & IC SCCS (piecewise) & smooth & -0.006 [0.003] & 0.081 [0.002] & 0.084 [0.000] & 0.958 [0.006] & 0.007 [0.000] & 0\\
	90 & IC SCCS (spline) & constant & 0.005 [0.003] & 0.083 [0.002] & 0.083 [0.000] & 0.945 [0.007] & 0.007 [0.000] & 24\\
	90 & IC SCCS (spline) & piecewise & -0.001 [0.003] & 0.084 [0.002] & 0.083 [0.000] & 0.946 [0.008] & 0.007 [0.000] & 254\\
	90 & IC SCCS (spline) & smooth & 0.006 [0.003] & 0.080 [0.002] & 0.083 [0.000] & 0.964 [0.006] & 0.006 [0.000] & 26\\
	90 & SCCS (midpoint) & constant & -0.446 [0.002] & 0.067 [0.001] & 0.065 [0.000] & 0.000 [0.000] & 0.203 [0.002] & 0\\
	90 & SCCS (midpoint) & piecewise & -0.493 [0.002] & 0.065 [0.001] & 0.065 [0.000] & 0.000 [0.000] & 0.248 [0.002] & 0\\
	90 & SCCS (midpoint) & smooth & -0.446 [0.002] & 0.065 [0.001] & 0.065 [0.000] & 0.000 [0.000] & 0.203 [0.002] & 0\\
	90 & SCCS (endpoint) & constant & -0.721 [0.002] & 0.071 [0.002] & 0.070 [0.000] & 0.000 [0.000] & 0.525 [0.003] & 0\\
	90 & SCCS (endpoint) & piecewise & -0.714 [0.002] & 0.068 [0.002] & 0.069 [0.000] & 0.000 [0.000] & 0.514 [0.003] & 0\\
	90 & SCCS (endpoint) & smooth & -0.718 [0.002] & 0.069 [0.002] & 0.069 [0.000] & 0.000 [0.000] & 0.520 [0.003] & 0\\
	90 & SCCS (random) & constant & -0.567 [0.002] & 0.064 [0.001] & 0.066 [0.000] & 0.000 [0.000] & 0.325 [0.002] & 0\\
	90 & SCCS (random) & piecewise & -0.580 [0.002] & 0.066 [0.001] & 0.065 [0.000] & 0.000 [0.000] & 0.341 [0.002] & 0\\
	90 & SCCS (random) & smooth & -0.570 [0.002] & 0.067 [0.001] & 0.066 [0.000] & 0.000 [0.000] & 0.329 [0.002] & 0\\
	180 & SCCS (exact) & constant & 0.002 [0.002] & 0.055 [0.001] & 0.057 [0.000] & 0.954 [0.007] & 0.003 [0.000] & 0\\
	180 & SCCS (exact) & piecewise & -0.002 [0.002] & 0.058 [0.001] & 0.056 [0.000] & 0.946 [0.007] & 0.003 [0.000] & 0\\
	180 & SCCS (exact) & smooth & 0.004 [0.002] & 0.056 [0.001] & 0.057 [0.000] & 0.948 [0.007] & 0.003 [0.000] & 0\\
	180 & IC SCCS (const) & constant & -0.004 [0.004] & 0.114 [0.003] & 0.111 [0.000] & 0.948 [0.007] & 0.013 [0.001] & 0\\
	180 & IC SCCS (const) & piecewise & 0.153 [0.003] & 0.106 [0.002] & 0.102 [0.000] & 0.647 [0.015] & 0.035 [0.001] & 0\\
	180 & IC SCCS (const) & smooth & 0.053 [0.003] & 0.103 [0.002] & 0.107 [0.000] & 0.921 [0.009] & 0.013 [0.001] & 0\\
	180 & IC SCCS (piecewise) & constant & 0.001 [0.004] & 0.117 [0.003] & 0.113 [0.000] & 0.936 [0.008] & 0.014 [0.001] & 0\\
	180 & IC SCCS (piecewise) & piecewise & 0.004 [0.004] & 0.111 [0.002] & 0.111 [0.000] & 0.946 [0.007] & 0.012 [0.001] & 0\\
	180 & IC SCCS (piecewise) & smooth & -0.012 [0.003] & 0.109 [0.002] & 0.112 [0.000] & 0.953 [0.007] & 0.012 [0.001] & 0\\
	180 & IC SCCS (spline) & constant & 0.018 [0.004] & 0.114 [0.003] & 0.111 [0.000] & 0.928 [0.008] & 0.013 [0.001] & 22\\
	180 & IC SCCS (spline) & piecewise & 0.019 [0.004] & 0.112 [0.003] & 0.110 [0.000] & 0.942 [0.007] & 0.013 [0.001] & 28\\
	180 & IC SCCS (spline) & smooth & 0.016 [0.003] & 0.107 [0.002] & 0.111 [0.000] & 0.947 [0.007] & 0.012 [0.001] & 15\\
	180 & SCCS (midpoint) & constant & -0.715 [0.002] & 0.073 [0.002] & 0.071 [0.000] & 0.000 [0.000] & 0.517 [0.003] & 0\\
	180 & SCCS (midpoint) & piecewise & -0.714 [0.002] & 0.071 [0.002] & 0.070 [0.000] & 0.000 [0.000] & 0.515 [0.003] & 0\\
	180 & SCCS (midpoint) & smooth & -0.702 [0.002] & 0.071 [0.002] & 0.070 [0.000] & 0.000 [0.000] & 0.498 [0.003] & 0\\
	180 & SCCS (endpoint) & constant & -0.758 [0.002] & 0.076 [0.002] & 0.074 [0.000] & 0.000 [0.000] & 0.581 [0.004] & 0\\
	180 & SCCS (endpoint) & piecewise & -0.747 [0.002] & 0.074 [0.002] & 0.073 [0.000] & 0.000 [0.000] & 0.564 [0.004] & 0\\
	180 & SCCS (endpoint) & smooth & -0.766 [0.002] & 0.074 [0.002] & 0.074 [0.000] & 0.000 [0.000] & 0.591 [0.004] & 0\\
	180 & SCCS (random) & constant & -0.742 [0.002] & 0.069 [0.002] & 0.070 [0.000] & 0.000 [0.000] & 0.556 [0.003] & 0\\
	180 & SCCS (random) & piecewise & -0.740 [0.002] & 0.070 [0.002] & 0.069 [0.000] & 0.000 [0.000] & 0.553 [0.003] & 0\\
	180 & SCCS (random) & smooth & -0.746 [0.002] & 0.068 [0.002] & 0.070 [0.000] & 0.000 [0.000] & 0.561 [0.003] & 0\\
	\bottomrule
	\caption{Average bias, empirical standard error (ESE), model based standard error (ASE), 95\% confidence interval coverage, mean-squared error and the number of infinite CI / SE estimates ($n_{NA}$) for simulation Study 1. The values in squared parenthesis are the associated Monte-Carlo standard errors.}
	\label{tab::sim1_bias}
\end{longtable}
}

\FloatBarrier
\clearpage
\newpage

\subsection{Simulation Study 2} \label{appendix::sim_results_study2}

{\fontsize{8.5}{10}\selectfont
	\begin{longtable}{rllllllr}
		\toprule
		Scenario & Method & Bias & ESE & ASE & Coverage & MSE & $n_{NA}$\\
		\midrule
		S1 & SCCS (exact) & 0.004 [0.002] & 0.060 [0.001] & 0.057 [0.000] & 0.937 [0.008] & 0.004 [0.000] & 0\\
		S1 & IC SCCS (spline) & -0.005 [0.003] & 0.083 [0.002] & 0.080 [0.000] & 0.933 [0.008] & 0.007 [0.000] & 6\\
		S1 & SCCS (midpoint) & -0.441 [0.002] & 0.067 [0.001] & 0.065 [0.000] & 0.000 [0.000] & 0.199 [0.002] & 0\\
		S1 & SCCS (endpoint) & -0.678 [0.002] & 0.069 [0.002] & 0.068 [0.000] & 0.000 [0.000] & 0.465 [0.003] & 0\\
		S1 & SCCS (random) & -0.513 [0.002] & 0.066 [0.001] & 0.065 [0.000] & 0.000 [0.000] & 0.267 [0.002] & 0\\
		S2 & SCCS (exact) & 0.001 [0.002] & 0.057 [0.001] & 0.057 [0.000] & 0.952 [0.007] & 0.003 [0.000] & 0\\
		S2 & IC SCCS (spline) & -0.003 [0.002] & 0.072 [0.002] & 0.070 [0.000] & 0.947 [0.007] & 0.005 [0.000] & 2\\
		S2 & SCCS (midpoint) & -0.284 [0.002] & 0.062 [0.001] & 0.062 [0.000] & 0.002 [0.001] & 0.084 [0.001] & 0\\
		S2 & SCCS (endpoint) & -0.490 [0.002] & 0.064 [0.001] & 0.064 [0.000] & 0.000 [0.000] & 0.244 [0.002] & 0\\
		S2 & SCCS (random) & -0.343 [0.002] & 0.062 [0.001] & 0.062 [0.000] & 0.000 [0.000] & 0.121 [0.001] & 0\\
		S3 & SCCS (exact) & -0.001 [0.002] & 0.058 [0.001] & 0.057 [0.000] & 0.946 [0.007] & 0.003 [0.000] & 0\\
		S3 & IC SCCS (spline) & -0.002 [0.002] & 0.074 [0.002] & 0.074 [0.000] & 0.943 [0.007] & 0.005 [0.000] & 6\\
		S3 & SCCS (midpoint) & -0.586 [0.002] & 0.066 [0.001] & 0.067 [0.000] & 0.000 [0.000] & 0.348 [0.002] & 0\\
		S3 & SCCS (endpoint) & -0.268 [0.002] & 0.060 [0.001] & 0.060 [0.000] & 0.006 [0.002] & 0.075 [0.001] & 0\\
		S3 & SCCS (random) & -0.406 [0.002] & 0.064 [0.001] & 0.063 [0.000] & 0.000 [0.000] & 0.169 [0.002] & 0\\
		S4a & SCCS (exact) & 0.000 [0.002] & 0.056 [0.001] & 0.057 [0.000] & 0.961 [0.006] & 0.003 [0.000] & 0\\
		S4a & IC SCCS (spline) & -0.025 [0.003] & 0.082 [0.002] & 0.081 [0.000] & 0.952 [0.007] & 0.007 [0.000] & 9\\
		S4a & SCCS (midpoint) & -0.484 [0.002] & 0.065 [0.001] & 0.066 [0.000] & 0.000 [0.000] & 0.239 [0.002] & 0\\
		S4a & SCCS (endpoint) & -0.486 [0.002] & 0.065 [0.001] & 0.064 [0.000] & 0.000 [0.000] & 0.241 [0.002] & 0\\
		S4a & SCCS (random) & -0.509 [0.002] & 0.065 [0.001] & 0.066 [0.000] & 0.000 [0.000] & 0.263 [0.002] & 0\\
		S4b & SCCS (exact) & -0.001 [0.002] & 0.057 [0.001] & 0.057 [0.000] & 0.953 [0.007] & 0.003 [0.000] & 0\\
		S4b & IC SCCS (spline) & -0.071 [0.003] & 0.084 [0.002] & 0.083 [0.000] & 0.874 [0.011] & 0.012 [0.001] & 72\\
		S4b & SCCS (midpoint) & -0.543 [0.002] & 0.069 [0.002] & 0.067 [0.000] & 0.000 [0.000] & 0.299 [0.002] & 0\\
		S4b & SCCS (endpoint) & -0.270 [0.002] & 0.061 [0.001] & 0.061 [0.000] & 0.003 [0.002] & 0.077 [0.001] & 0\\
		S4b & SCCS (random) & -0.503 [0.002] & 0.066 [0.001] & 0.066 [0.000] & 0.000 [0.000] & 0.257 [0.002] & 0\\
		\bottomrule
		\caption{Average bias, empirical standard error (ESE), model based standard error (ASE), 95\% confidence interval coverage, mean-squared error and the number of infinite CI / SE estimates ($n_{NA}$) for simulation Study 2. The values in squared parenthesis are the associated Monte-Carlo standard errors.}
	\end{longtable}
}

\FloatBarrier
\clearpage
\newpage

\subsection{Using a Smaller $n$} \label{appendix::sim_results_n20000}

\begin{figure}[!htb]
	\centering
	\includegraphics[width=0.9\linewidth]{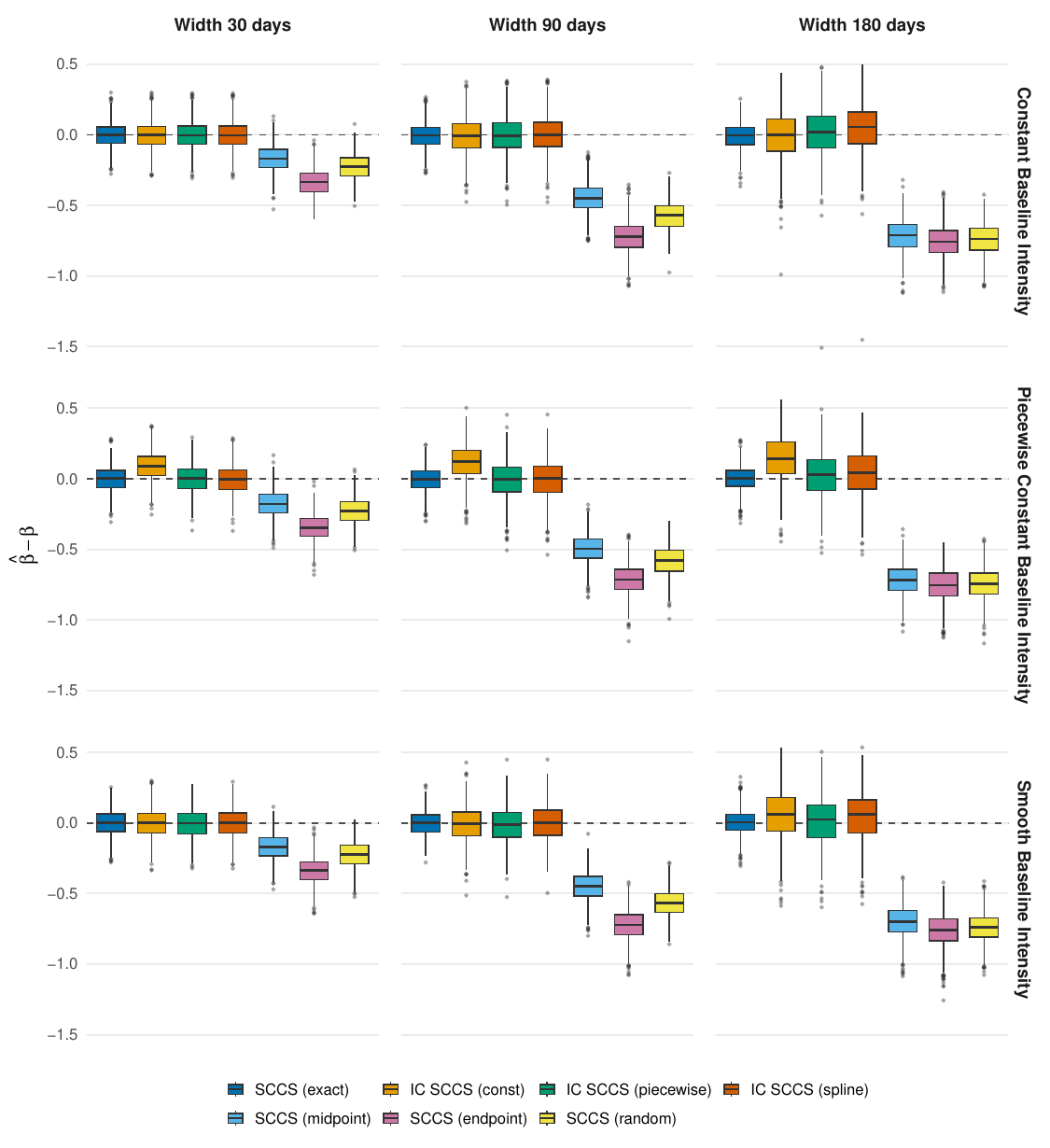}
	\caption{Boxplots of the difference between the estimated and true log IRR ($\beta$) for different widths of the censoring intervals and different true baseline intensity functions in simulation Study 1. All simulation scenarios use the same process to generate the exposure instances with a time-varying baseline intensity. 1,000 simulation repetitions with a sample size of $n = 20{,}000$ were used.}
	\label{fig::sim1_n20000}
\end{figure}

To investigate the performance of the proposed method in a more challenging scenario, we repeated simulation Study 1 with a smaller sample size of $n = 20{,}000$. The average number of total observed events was 897.18, with 828.51 individuals experiencing at least one event on average. Among these the average number of total observed exposure episodes was 2,100.12, with 710.63 individuals experiencing at least one exposure episode on average. Results are shown in Figure~\ref{fig::sim1_n20000} and Table~\ref{tab::sim1_bias_n20000}. There are no substantial differences to the main results, except that all methods have a higher variance, as expected.

\clearpage
\newpage

{\fontsize{8}{9}\selectfont
	\begin{longtable}{rlllllllr}
		\toprule
		$w$ & Method & Baseline & Bias & ESE & ASE & Coverage & MSE & $n_{NA}$\\
		\midrule
		30 & SCCS (exact) & constant & 0.000 [0.003] & 0.088 [0.002] & 0.091 [0.000] & 0.953 [0.007] & 0.008 [0.000] & 0\\
		30 & SCCS (exact) & piecewise & 0.000 [0.003] & 0.091 [0.002] & 0.089 [0.000] & 0.949 [0.007] & 0.008 [0.000] & 0\\
		30 & SCCS (exact) & smooth & 0.002 [0.003] & 0.092 [0.002] & 0.091 [0.000] & 0.950 [0.007] & 0.008 [0.000] & 0\\
		30 & IC SCCS (const) & constant & -0.002 [0.003] & 0.097 [0.002] & 0.101 [0.000] & 0.957 [0.006] & 0.009 [0.000] & 0\\
		30 & IC SCCS (const) & piecewise & 0.092 [0.003] & 0.100 [0.002] & 0.098 [0.000] & 0.834 [0.012] & 0.018 [0.001] & 0\\
		30 & IC SCCS (const) & smooth & -0.001 [0.003] & 0.102 [0.002] & 0.101 [0.000] & 0.953 [0.007] & 0.010 [0.000] & 0\\
		30 & IC SCCS (piecewise) & constant & -0.001 [0.003] & 0.098 [0.002] & 0.102 [0.000] & 0.960 [0.006] & 0.010 [0.000] & 0\\
		30 & IC SCCS (piecewise) & piecewise & 0.001 [0.003] & 0.102 [0.002] & 0.100 [0.000] & 0.952 [0.007] & 0.010 [0.000] & 0\\
		30 & IC SCCS (piecewise) & smooth & -0.004 [0.003] & 0.104 [0.002] & 0.102 [0.000] & 0.944 [0.007] & 0.011 [0.000] & 0\\
		30 & IC SCCS (spline) & constant & -0.001 [0.003] & 0.098 [0.002] & 0.102 [0.000] & 0.962 [0.006] & 0.010 [0.000] & 1\\
		30 & IC SCCS (spline) & piecewise & -0.004 [0.003] & 0.103 [0.002] & 0.101 [0.000] & 0.950 [0.007] & 0.011 [0.000] & 45\\
		30 & IC SCCS (spline) & smooth & -0.001 [0.003] & 0.105 [0.002] & 0.102 [0.000] & 0.939 [0.008] & 0.011 [0.000] & 7\\
		30 & SCCS (midpoint) & constant & -0.169 [0.003] & 0.094 [0.002] & 0.095 [0.000] & 0.563 [0.016] & 0.037 [0.001] & 0\\
		30 & SCCS (midpoint) & piecewise & -0.175 [0.003] & 0.095 [0.002] & 0.093 [0.000] & 0.515 [0.016] & 0.040 [0.001] & 0\\
		30 & SCCS (midpoint) & smooth & -0.170 [0.003] & 0.096 [0.002] & 0.095 [0.000] & 0.577 [0.016] & 0.038 [0.001] & 0\\
		30 & SCCS (endpoint) & constant & -0.336 [0.003] & 0.099 [0.002] & 0.098 [0.000] & 0.066 [0.008] & 0.123 [0.002] & 0\\
		30 & SCCS (endpoint) & piecewise & -0.346 [0.003] & 0.095 [0.002] & 0.097 [0.000] & 0.039 [0.006] & 0.128 [0.002] & 0\\
		30 & SCCS (endpoint) & smooth & -0.337 [0.003] & 0.096 [0.002] & 0.098 [0.000] & 0.063 [0.008] & 0.123 [0.002] & 0\\
		30 & SCCS (random) & constant & -0.227 [0.003] & 0.094 [0.002] & 0.096 [0.000] & 0.339 [0.015] & 0.060 [0.001] & 0\\
		30 & SCCS (random) & piecewise & -0.229 [0.003] & 0.095 [0.002] & 0.094 [0.000] & 0.317 [0.015] & 0.062 [0.001] & 0\\
		30 & SCCS (random) & smooth & -0.224 [0.003] & 0.097 [0.002] & 0.096 [0.000] & 0.340 [0.015] & 0.059 [0.001] & 0\\
		90 & SCCS (exact) & constant & -0.005 [0.003] & 0.091 [0.002] & 0.091 [0.000] & 0.937 [0.008] & 0.008 [0.000] & 0\\
		90 & SCCS (exact) & piecewise & -0.005 [0.003] & 0.089 [0.002] & 0.089 [0.000] & 0.951 [0.007] & 0.008 [0.000] & 0\\
		90 & SCCS (exact) & smooth & -0.002 [0.003] & 0.089 [0.002] & 0.091 [0.000] & 0.955 [0.007] & 0.008 [0.000] & 0\\
		90 & IC SCCS (const) & constant & -0.007 [0.004] & 0.133 [0.003] & 0.130 [0.000] & 0.936 [0.008] & 0.018 [0.001] & 0\\
		90 & IC SCCS (const) & piecewise & 0.119 [0.004] & 0.126 [0.003] & 0.124 [0.000] & 0.815 [0.012] & 0.030 [0.001] & 0\\
		90 & IC SCCS (const) & smooth & -0.010 [0.004] & 0.125 [0.003] & 0.130 [0.000] & 0.966 [0.006] & 0.016 [0.001] & 0\\
		90 & IC SCCS (piecewise) & constant & -0.006 [0.004] & 0.136 [0.003] & 0.133 [0.000] & 0.936 [0.008] & 0.019 [0.001] & 0\\
		90 & IC SCCS (piecewise) & piecewise & -0.003 [0.004] & 0.134 [0.003] & 0.131 [0.000] & 0.951 [0.007] & 0.018 [0.001] & 0\\
		90 & IC SCCS (piecewise) & smooth & -0.014 [0.004] & 0.129 [0.003] & 0.133 [0.000] & 0.966 [0.006] & 0.017 [0.001] & 0\\
		90 & IC SCCS (spline) & constant & 0.003 [0.004] & 0.134 [0.003] & 0.132 [0.000] & 0.938 [0.008] & 0.018 [0.001] & 42\\
		90 & IC SCCS (spline) & piecewise & 0.000 [0.004] & 0.133 [0.003] & 0.132 [0.000] & 0.946 [0.009] & 0.018 [0.001] & 337\\
		90 & IC SCCS (spline) & smooth & 0.002 [0.004] & 0.127 [0.003] & 0.132 [0.000] & 0.968 [0.006] & 0.016 [0.001] & 86\\
		90 & SCCS (midpoint) & constant & -0.448 [0.003] & 0.104 [0.002] & 0.104 [0.000] & 0.012 [0.003] & 0.212 [0.003] & 0\\
		90 & SCCS (midpoint) & piecewise & -0.496 [0.003] & 0.103 [0.002] & 0.103 [0.000] & 0.000 [0.000] & 0.257 [0.003] & 0\\
		90 & SCCS (midpoint) & smooth & -0.449 [0.003] & 0.104 [0.002] & 0.104 [0.000] & 0.002 [0.001] & 0.213 [0.003] & 0\\
		90 & SCCS (endpoint) & constant & -0.724 [0.004] & 0.113 [0.003] & 0.110 [0.000] & 0.000 [0.000] & 0.537 [0.005] & 0\\
		90 & SCCS (endpoint) & piecewise & -0.714 [0.003] & 0.108 [0.002] & 0.109 [0.000] & 0.000 [0.000] & 0.521 [0.005] & 0\\
		90 & SCCS (endpoint) & smooth & -0.723 [0.003] & 0.108 [0.002] & 0.110 [0.000] & 0.000 [0.000] & 0.534 [0.005] & 0\\
		90 & SCCS (random) & constant & -0.572 [0.003] & 0.105 [0.002] & 0.105 [0.000] & 0.000 [0.000] & 0.339 [0.004] & 0\\
		90 & SCCS (random) & piecewise & -0.581 [0.003] & 0.105 [0.002] & 0.103 [0.000] & 0.000 [0.000] & 0.349 [0.004] & 0\\
		90 & SCCS (random) & smooth & -0.568 [0.003] & 0.100 [0.002] & 0.105 [0.000] & 0.000 [0.000] & 0.333 [0.004] & 0\\
		180 & SCCS (exact) & constant & -0.005 [0.003] & 0.091 [0.002] & 0.091 [0.000] & 0.948 [0.007] & 0.008 [0.000] & 0\\
		180 & SCCS (exact) & piecewise & 0.002 [0.003] & 0.087 [0.002] & 0.089 [0.000] & 0.948 [0.007] & 0.008 [0.000] & 0\\
		180 & SCCS (exact) & smooth & 0.004 [0.003] & 0.091 [0.002] & 0.091 [0.000] & 0.951 [0.007] & 0.008 [0.000] & 0\\
		180 & IC SCCS (const) & constant & -0.010 [0.006] & 0.180 [0.004] & 0.177 [0.001] & 0.953 [0.007] & 0.033 [0.002] & 0\\
		180 & IC SCCS (const) & piecewise & 0.147 [0.005] & 0.162 [0.004] & 0.163 [0.000] & 0.822 [0.012] & 0.048 [0.002] & 0\\
		180 & IC SCCS (const) & smooth & 0.057 [0.005] & 0.173 [0.004] & 0.171 [0.000] & 0.921 [0.009] & 0.033 [0.001] & 0\\
		180 & IC SCCS (piecewise) & constant & 0.015 [0.006] & 0.176 [0.004] & 0.173 [0.000] & 0.953 [0.007] & 0.031 [0.003] & 2\\
		180 & IC SCCS (piecewise) & piecewise & 0.025 [0.005] & 0.162 [0.004] & 0.169 [0.000] & 0.953 [0.007] & 0.027 [0.001] & 5\\
		180 & IC SCCS (piecewise) & smooth & 0.014 [0.005] & 0.170 [0.004] & 0.172 [0.000] & 0.950 [0.007] & 0.029 [0.001] & 3\\
		180 & IC SCCS (spline) & constant & 0.044 [0.006] & 0.176 [0.004] & 0.178 [0.006] & 0.934 [0.008] & 0.033 [0.002] & 37\\
		180 & IC SCCS (spline) & piecewise & 0.044 [0.005] & 0.165 [0.004] & 0.171 [0.000] & 0.942 [0.008] & 0.029 [0.001] & 40\\
		180 & IC SCCS (spline) & smooth & 0.049 [0.005] & 0.171 [0.004] & 0.172 [0.000] & 0.932 [0.008] & 0.031 [0.001] & 36\\
		180 & SCCS (midpoint) & constant & -0.713 [0.004] & 0.115 [0.003] & 0.112 [0.000] & 0.000 [0.000] & 0.521 [0.005] & 0\\
		180 & SCCS (midpoint) & piecewise & -0.717 [0.003] & 0.109 [0.002] & 0.110 [0.000] & 0.000 [0.000] & 0.526 [0.005] & 0\\
		180 & SCCS (midpoint) & smooth & -0.703 [0.004] & 0.114 [0.003] & 0.111 [0.000] & 0.000 [0.000] & 0.507 [0.005] & 0\\
		180 & SCCS (endpoint) & constant & -0.759 [0.004] & 0.116 [0.003] & 0.118 [0.000] & 0.000 [0.000] & 0.589 [0.006] & 0\\
		180 & SCCS (endpoint) & piecewise & -0.753 [0.004] & 0.119 [0.003] & 0.116 [0.000] & 0.000 [0.000] & 0.581 [0.006] & 0\\
		180 & SCCS (endpoint) & smooth & -0.761 [0.004] & 0.120 [0.003] & 0.117 [0.000] & 0.000 [0.000] & 0.594 [0.006] & 0\\
		180 & SCCS (random) & constant & -0.740 [0.003] & 0.110 [0.002] & 0.111 [0.000] & 0.000 [0.000] & 0.559 [0.005] & 0\\
		180 & SCCS (random) & piecewise & -0.743 [0.004] & 0.111 [0.002] & 0.109 [0.000] & 0.000 [0.000] & 0.565 [0.005] & 0\\
		180 & SCCS (random) & smooth & -0.742 [0.003] & 0.107 [0.002] & 0.111 [0.000] & 0.000 [0.000] & 0.562 [0.005] & 0\\
		\bottomrule
		\caption{Average bias, empirical standard error (ESE), model based standard error (ASE), 95\% confidence interval coverage, mean-squared error and the number of infinite CI / SE estimates ($n_{NA}$) for simulation Study 1 repeated with $n = 20{,}000$, leaving everything else unchanged. The values in squared parenthesis are the associated Monte-Carlo standard errors.}
		\label{tab::sim1_bias_n20000}
	\end{longtable}
}

\FloatBarrier
\clearpage
\newpage

\subsection{Under No Exposure Effect} \label{appendix::sim_results_irr1}

To investigate how well the method performs in finite samples if there is no true exposure effect and to check whether the estimated confidence intervals keep the type-I error, we repeated simulation Study 1 with a true IRR of 1. In this scenario, the average number of total observed events was 1,972.99, with 1,858.1 individuals experiencing at least one event on average. Among these the average number of total observed exposure episodes was 4,434.43, with 1,563.72 individuals experiencing at least one exposure episode on average.
\par
\begin{figure}[!htb]
	\centering
	\includegraphics[width=0.9\linewidth]{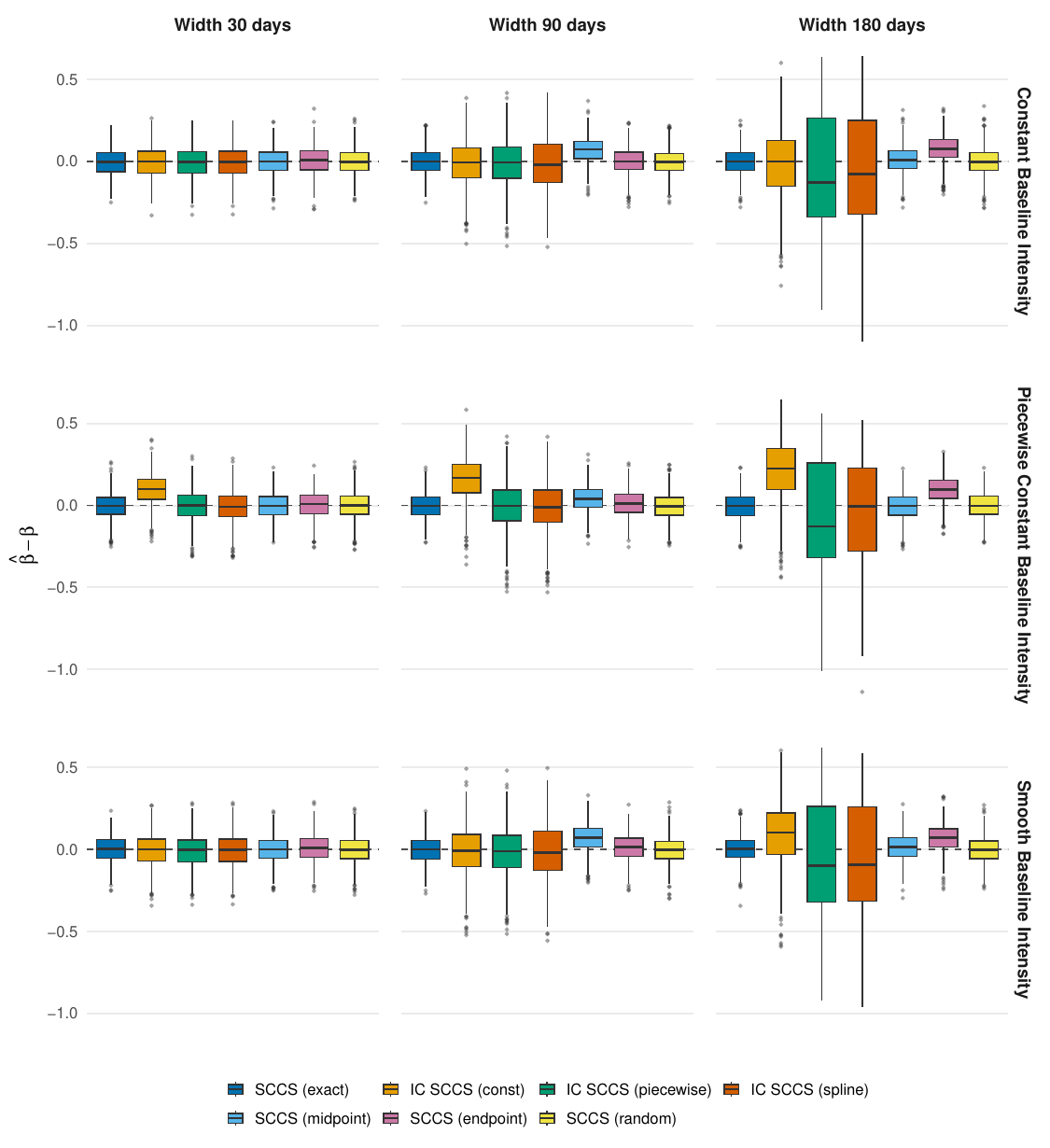}
	\caption{Boxplots of the difference between the estimated and true log IRR ($\beta$) for different widths of the censoring intervals and different true baseline intensity functions in simulation Study 1. All simulation scenarios use the same process to generate the exposure instances with a time-varying baseline intensity. 1,000 simulation repetitions with a sample size of $n = 50{,}000$ were used. In this simulation, the true IRR equals 1 (no effect).}
	\label{fig::sim1_irr1}
\end{figure}

\medskip
Figure~\ref{fig::sim1_irr1} shows the same boxplot-based visualization as was used for simulation Study 1 for this additional simulation study and Table~\ref{tab::sim1_bias_irr1} shows the corresponding performance statistics. The results are very similar to the main simulation study. Under appropriate specification of the baseline hazard, the proposed method remains unbiased and has adequate CI coverage (keeping the type-I error) under a censoring width of 30 and 90 days. The bias of the imputation methods is also a lot smaller than before. At a censoring width of 180, some bias appears in the likelihood approach, likely due to a lack of signal in the data given the rough coarsening, leading to numerical instabilities. This can also be seen in the number of simulation runs where it was impossible to obtain a finite CI due to issues when inverting the Hessian ($n_{NA}$).

\clearpage
\newpage

{\fontsize{8}{9}\selectfont
	\begin{longtable}{rlllllllr}
		\toprule
		$w$ & Method & Baseline & Bias & ESE & ASE & Coverage & MSE & $n_{NA}$\\
		\midrule
		30 & SCCS (exact) & constant & -0.003 [0.003] & 0.083 [0.002] & 0.082 [0.000] & 0.950 [0.007] & 0.007 [0.000] & 0\\
		30 & SCCS (exact) & piecewise & -0.005 [0.003] & 0.080 [0.002] & 0.080 [0.000] & 0.947 [0.007] & 0.006 [0.000] & 0\\
		30 & SCCS (exact) & smooth & 0.001 [0.003] & 0.082 [0.002] & 0.082 [0.000] & 0.951 [0.007] & 0.007 [0.000] & 0\\
		30 & IC SCCS (const) & constant & -0.003 [0.003] & 0.096 [0.002] & 0.097 [0.000] & 0.951 [0.007] & 0.009 [0.000] & 0\\
		30 & IC SCCS (const) & piecewise & 0.097 [0.003] & 0.092 [0.002] & 0.093 [0.000] & 0.793 [0.013] & 0.018 [0.001] & 0\\
		30 & IC SCCS (const) & smooth & -0.005 [0.003] & 0.097 [0.002] & 0.097 [0.000] & 0.959 [0.006] & 0.009 [0.000] & 0\\
		30 & IC SCCS (piecewise) & constant & -0.003 [0.003] & 0.097 [0.002] & 0.098 [0.000] & 0.948 [0.007] & 0.009 [0.000] & 0\\
		30 & IC SCCS (piecewise) & piecewise & -0.003 [0.003] & 0.095 [0.002] & 0.096 [0.000] & 0.948 [0.007] & 0.009 [0.000] & 0\\
		30 & IC SCCS (piecewise) & smooth & -0.009 [0.003] & 0.097 [0.002] & 0.098 [0.000] & 0.956 [0.006] & 0.010 [0.000] & 0\\
		30 & IC SCCS (spline) & constant & -0.003 [0.003] & 0.097 [0.002] & 0.098 [0.000] & 0.952 [0.007] & 0.009 [0.000] & 0\\
		30 & IC SCCS (spline) & piecewise & -0.009 [0.003] & 0.095 [0.002] & 0.096 [0.000] & 0.953 [0.007] & 0.009 [0.000] & 2\\
		30 & IC SCCS (spline) & smooth & -0.006 [0.003] & 0.098 [0.002] & 0.098 [0.000] & 0.956 [0.006] & 0.010 [0.000] & 0\\
		30 & SCCS (midpoint) & constant & -0.001 [0.003] & 0.081 [0.002] & 0.082 [0.000] & 0.957 [0.006] & 0.007 [0.000] & 0\\
		30 & SCCS (midpoint) & piecewise & -0.003 [0.003] & 0.082 [0.002] & 0.081 [0.000] & 0.942 [0.007] & 0.007 [0.000] & 0\\
		30 & SCCS (midpoint) & smooth & -0.001 [0.003] & 0.082 [0.002] & 0.082 [0.000] & 0.954 [0.007] & 0.007 [0.000] & 0\\
		30 & SCCS (endpoint) & constant & 0.007 [0.003] & 0.083 [0.002] & 0.082 [0.000] & 0.943 [0.007] & 0.007 [0.000] & 0\\
		30 & SCCS (endpoint) & piecewise & 0.006 [0.003] & 0.080 [0.002] & 0.080 [0.000] & 0.953 [0.007] & 0.006 [0.000] & 0\\
		30 & SCCS (endpoint) & smooth & 0.011 [0.003] & 0.082 [0.002] & 0.082 [0.000] & 0.939 [0.008] & 0.007 [0.000] & 0\\
		30 & SCCS (random) & constant & -0.001 [0.003] & 0.081 [0.002] & 0.082 [0.000] & 0.958 [0.006] & 0.006 [0.000] & 0\\
		30 & SCCS (random) & piecewise & -0.001 [0.003] & 0.081 [0.002] & 0.080 [0.000] & 0.948 [0.007] & 0.007 [0.000] & 0\\
		30 & SCCS (random) & smooth & -0.003 [0.003] & 0.083 [0.002] & 0.082 [0.000] & 0.950 [0.007] & 0.007 [0.000] & 0\\
		90 & SCCS (exact) & constant & -0.002 [0.003] & 0.081 [0.002] & 0.082 [0.000] & 0.955 [0.007] & 0.007 [0.000] & 0\\
		90 & SCCS (exact) & piecewise & -0.005 [0.003] & 0.079 [0.002] & 0.080 [0.000] & 0.952 [0.007] & 0.006 [0.000] & 0\\
		90 & SCCS (exact) & smooth & 0.000 [0.003] & 0.083 [0.002] & 0.082 [0.000] & 0.948 [0.007] & 0.007 [0.000] & 0\\
		90 & IC SCCS (const) & constant & -0.007 [0.004] & 0.139 [0.003] & 0.144 [0.000] & 0.958 [0.006] & 0.019 [0.001] & 0\\
		90 & IC SCCS (const) & piecewise & 0.161 [0.004] & 0.131 [0.003] & 0.131 [0.000] & 0.718 [0.014] & 0.043 [0.001] & 0\\
		90 & IC SCCS (const) & smooth & -0.014 [0.005] & 0.146 [0.003] & 0.145 [0.000] & 0.949 [0.007] & 0.021 [0.001] & 0\\
		90 & IC SCCS (piecewise) & constant & -0.007 [0.004] & 0.140 [0.003] & 0.147 [0.000] & 0.957 [0.006] & 0.020 [0.001] & 0\\
		90 & IC SCCS (piecewise) & piecewise & -0.008 [0.005] & 0.144 [0.003] & 0.143 [0.000] & 0.950 [0.007] & 0.021 [0.001] & 0\\
		90 & IC SCCS (piecewise) & smooth & -0.015 [0.005] & 0.146 [0.003] & 0.146 [0.000] & 0.951 [0.007] & 0.022 [0.001] & 0\\
		90 & IC SCCS (spline) & constant & -0.009 [0.005] & 0.156 [0.003] & 0.147 [0.001] & 0.943 [0.007] & 0.024 [0.001] & 7\\
		90 & IC SCCS (spline) & piecewise & -0.013 [0.005] & 0.150 [0.003] & 0.145 [0.001] & 0.954 [0.009] & 0.023 [0.001] & 455\\
		90 & IC SCCS (spline) & smooth & -0.015 [0.005] & 0.164 [0.004] & 0.147 [0.001] & 0.932 [0.008] & 0.027 [0.001] & 16\\
		90 & SCCS (midpoint) & constant & 0.072 [0.002] & 0.078 [0.002] & 0.082 [0.000] & 0.866 [0.011] & 0.011 [0.000] & 0\\
		90 & SCCS (midpoint) & piecewise & 0.042 [0.003] & 0.080 [0.002] & 0.081 [0.000] & 0.913 [0.009] & 0.008 [0.000] & 0\\
		90 & SCCS (midpoint) & smooth & 0.070 [0.003] & 0.084 [0.002] & 0.082 [0.000] & 0.850 [0.011] & 0.012 [0.000] & 0\\
		90 & SCCS (endpoint) & constant & 0.003 [0.003] & 0.081 [0.002] & 0.082 [0.000] & 0.940 [0.008] & 0.007 [0.000] & 0\\
		90 & SCCS (endpoint) & piecewise & 0.013 [0.003] & 0.080 [0.002] & 0.081 [0.000] & 0.948 [0.007] & 0.007 [0.000] & 0\\
		90 & SCCS (endpoint) & smooth & 0.013 [0.003] & 0.083 [0.002] & 0.081 [0.000] & 0.929 [0.008] & 0.007 [0.000] & 0\\
		90 & SCCS (random) & constant & -0.001 [0.002] & 0.079 [0.002] & 0.082 [0.000] & 0.952 [0.007] & 0.006 [0.000] & 0\\
		90 & SCCS (random) & piecewise & -0.004 [0.003] & 0.082 [0.002] & 0.081 [0.000] & 0.942 [0.007] & 0.007 [0.000] & 0\\
		90 & SCCS (random) & smooth & -0.002 [0.003] & 0.084 [0.002] & 0.082 [0.000] & 0.946 [0.007] & 0.007 [0.000] & 0\\
		180 & SCCS (exact) & constant & -0.002 [0.003] & 0.079 [0.002] & 0.082 [0.000] & 0.950 [0.007] & 0.006 [0.000] & 0\\
		180 & SCCS (exact) & piecewise & -0.004 [0.003] & 0.081 [0.002] & 0.080 [0.000] & 0.950 [0.007] & 0.006 [0.000] & 0\\
		180 & SCCS (exact) & smooth & 0.002 [0.003] & 0.081 [0.002] & 0.082 [0.000] & 0.959 [0.006] & 0.007 [0.000] & 0\\
		180 & IC SCCS (const) & constant & -0.015 [0.007] & 0.208 [0.005] & 0.212 [0.001] & 0.956 [0.006] & 0.043 [0.002] & 0\\
		180 & IC SCCS (const) & piecewise & 0.211 [0.006] & 0.186 [0.004] & 0.181 [0.001] & 0.709 [0.014] & 0.079 [0.003] & 0\\
		180 & IC SCCS (const) & smooth & 0.090 [0.006] & 0.199 [0.004] & 0.197 [0.001] & 0.892 [0.010] & 0.048 [0.002] & 0\\
		180 & IC SCCS (piecewise) & constant & -0.046 [0.011] & 0.335 [0.007] & 0.191 [0.002] & 0.695 [0.015] & 0.114 [0.003] & 4\\
		180 & IC SCCS (piecewise) & piecewise & -0.046 [0.010] & 0.331 [0.007] & 0.189 [0.002] & 0.702 [0.014] & 0.112 [0.003] & 2\\
		180 & IC SCCS (piecewise) & smooth & -0.036 [0.010] & 0.330 [0.007] & 0.187 [0.002] & 0.691 [0.015] & 0.110 [0.003] & 2\\
		180 & IC SCCS (spline) & constant & -0.046 [0.011] & 0.338 [0.008] & 0.206 [0.002] & 0.775 [0.014] & 0.117 [0.004] & 59\\
		180 & IC SCCS (spline) & piecewise & -0.051 [0.017] & 0.529 [0.012] & 0.205 [0.002] & 0.825 [0.012] & 0.282 [0.185] & 54\\
		180 & IC SCCS (spline) & smooth & -0.041 [0.011] & 0.335 [0.007] & 0.202 [0.002] & 0.758 [0.014] & 0.114 [0.004] & 52\\
		180 & SCCS (midpoint) & constant & 0.010 [0.003] & 0.081 [0.002] & 0.083 [0.000] & 0.948 [0.007] & 0.007 [0.000] & 0\\
		180 & SCCS (midpoint) & piecewise & -0.004 [0.003] & 0.083 [0.002] & 0.082 [0.000] & 0.945 [0.007] & 0.007 [0.000] & 0\\
		180 & SCCS (midpoint) & smooth & 0.016 [0.003] & 0.084 [0.002] & 0.083 [0.000] & 0.942 [0.007] & 0.007 [0.000] & 0\\
		180 & SCCS (endpoint) & constant & 0.076 [0.003] & 0.085 [0.002] & 0.084 [0.000] & 0.843 [0.012] & 0.013 [0.000] & 0\\
		180 & SCCS (endpoint) & piecewise & 0.097 [0.003] & 0.082 [0.002] & 0.083 [0.000] & 0.770 [0.013] & 0.016 [0.001] & 0\\
		180 & SCCS (endpoint) & smooth & 0.070 [0.003] & 0.086 [0.002] & 0.083 [0.000] & 0.829 [0.012] & 0.012 [0.000] & 0\\
		180 & SCCS (random) & constant & -0.001 [0.003] & 0.083 [0.002] & 0.082 [0.000] & 0.954 [0.007] & 0.007 [0.000] & 0\\
		180 & SCCS (random) & piecewise & -0.001 [0.003] & 0.082 [0.002] & 0.081 [0.000] & 0.942 [0.007] & 0.007 [0.000] & 0\\
		180 & SCCS (random) & smooth & -0.002 [0.003] & 0.080 [0.002] & 0.082 [0.000] & 0.953 [0.007] & 0.006 [0.000] & 0\\
		\bottomrule
		\caption{Average bias, empirical standard error (ESE), model based standard error (ASE), 95\% confidence interval coverage, mean-squared error and the number of infinite CI / SE estimates ($n_{NA}$) for simulation Study 1 repeated with $\beta = 0$, leaving everything else unchanged. The values in squared parentheses are the associated Monte-Carlo standard errors.}
		\label{tab::sim1_bias_irr1}
	\end{longtable}
}

\FloatBarrier
\clearpage
\newpage

\section{Further Results on the Applied Example} \label{appendix::example}

\begin{figure}[!htb]
	\centering
	\includegraphics[width=\linewidth]{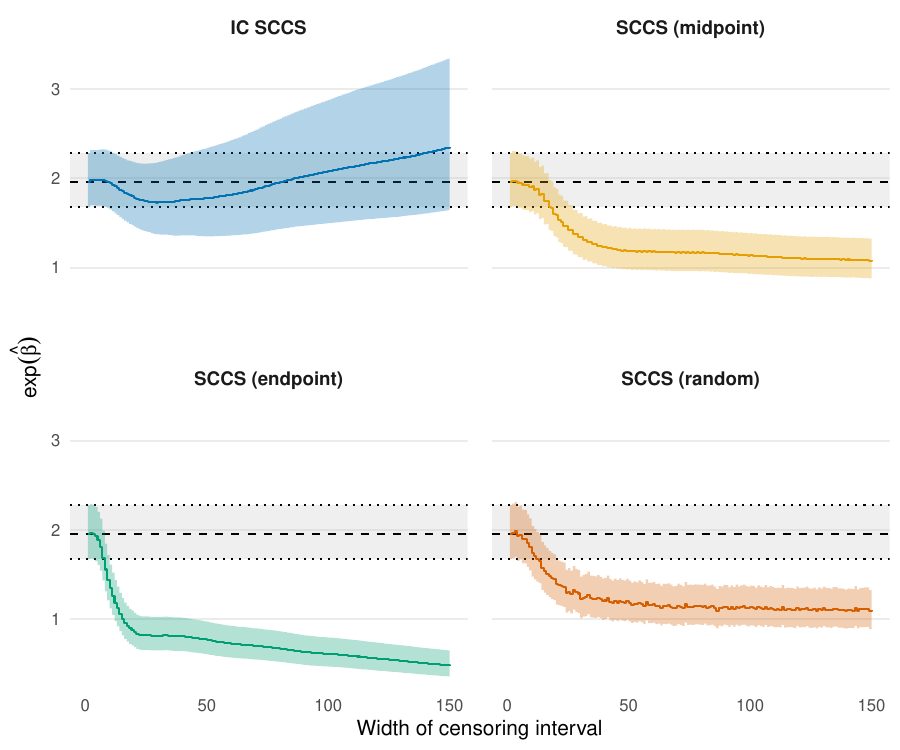}
	\caption{Average IRR ($\exp(\hat{\beta})$) and associated 95\% CI of the estimates over all $w$ artificial censoring grid origins for different censoring widths $w$ and for all considered methods in the applied example. The black dashed and dotted lines show the point estimate and 95\% CI obtained using the SCCS with exact event dates.}
	\label{fig::example_curves}
\end{figure}

\begin{figure}[!htb]
	\centering
	\includegraphics[width=\linewidth]{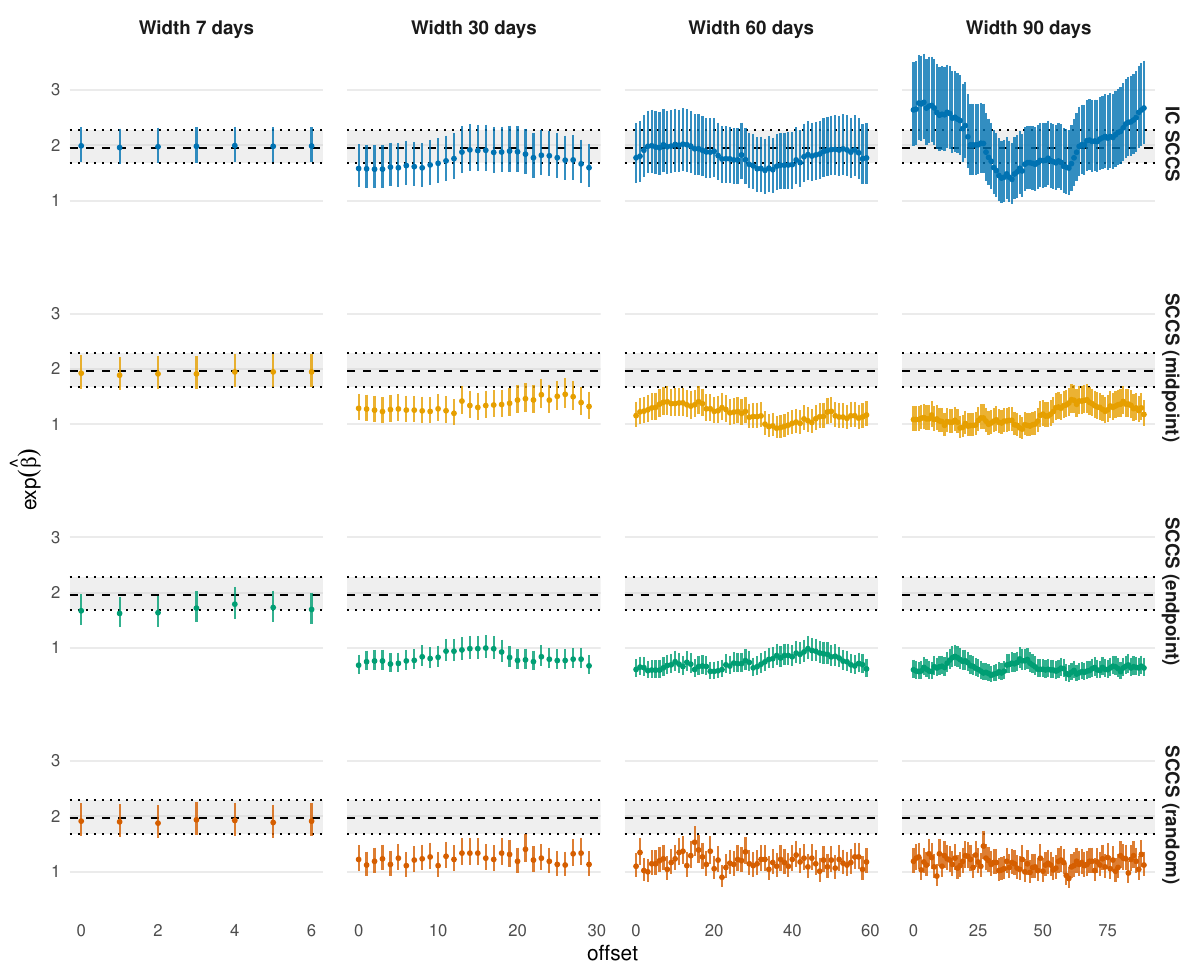}
	\caption{Censoring-grid-origin specific IRR ($\exp(\hat{\beta})$) and associated 95\% CI for all censoring widths $w$ and for all considered methods in the applied example. The black dashed and dotted lines show the point estimate and 95\% CI obtained using the SCCS with exact event dates.}
	\label{fig::example_est_origin}
\end{figure}

Figure~\ref{fig::example_curves} shows the estimated IRR and associated 95\% CI for all integer censoring widths between 1 and 150, instead of just using a few specific values. The overall results remain unchanged, even with larger censoring widths. In real applications, however, users would not be able to average over censoring grids of different origins as shown here. A single censoring grid (for example billing quarters) would be set by the actual data generation process. We therefore additionally show all censoring-grid-origin specific estimates in Figure~\ref{fig::example_est_origin}. Interestingly, across all considered methods, clear differences between the estimates that go beyond sampling noise can be seen. The reason might be that exposure times are clustered fairly heavily and even in the standard SCCS, an age effect is hard to separate from an exposure effect when everyone is exposed at nearly the same time. Coarsening makes this worse and depending on the specific censoring grids, the baseline intensity shape may thus be hard to identify even using the correct likelihood.

\begin{figure}[!htb]
	\centering
	\includegraphics[width=\linewidth]{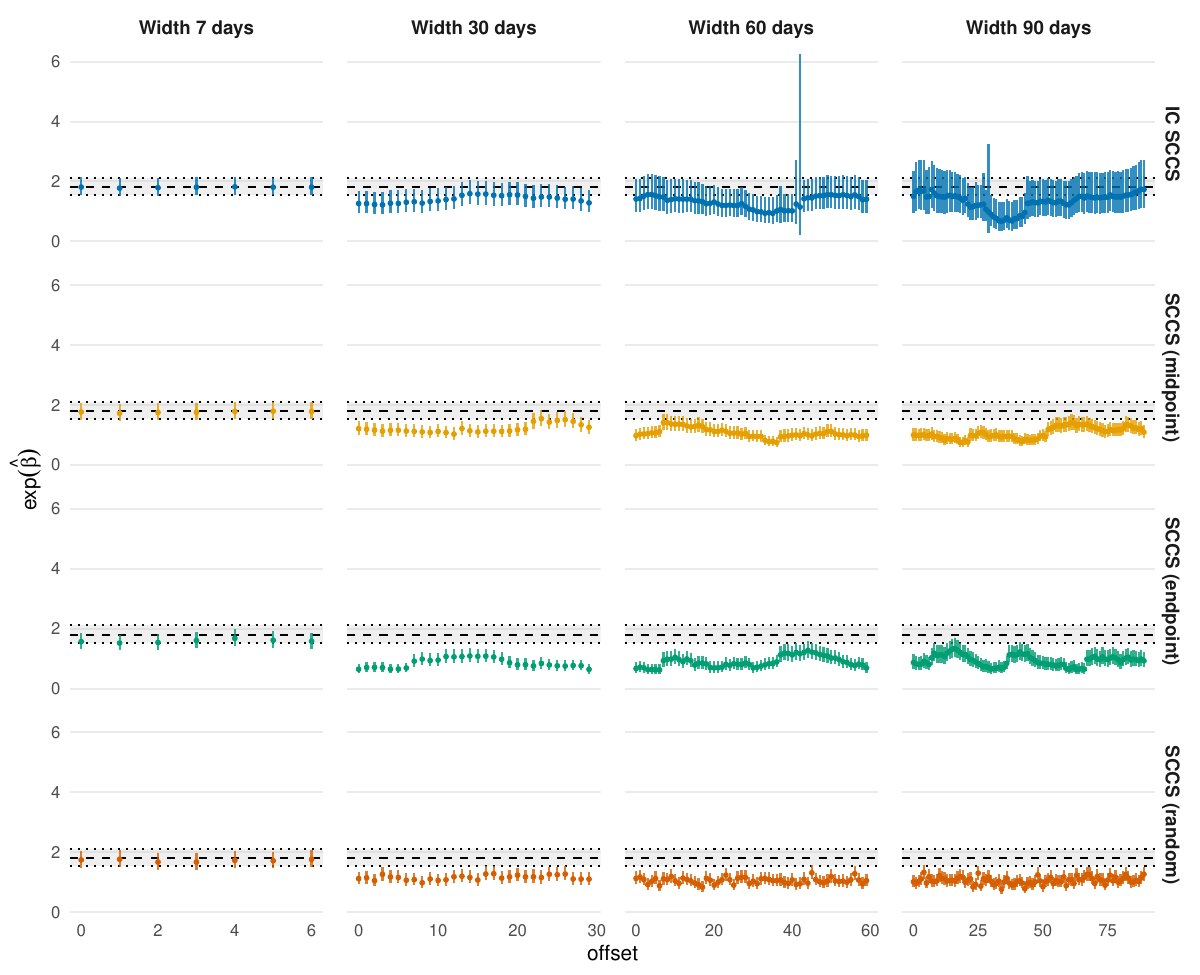}
	\caption{Censoring-grid-origin specific IRR ($\exp(\hat{\beta})$) and associated 95\% CI for all censoring widths $w$ and for all considered methods in the applied example where the baseline intensity was modeled using splines. The black dashed and dotted lines show the point estimate and 95\% CI obtained using the SCCS with exact event dates, also using a similar spline specification.}
	\label{fig::example_est_origin_spline}
\end{figure}

Additionally, we performed a sensitivity analysis, in which we used a flexible spline model for the outcome baseline intensity in both the SCCS that relies on exact times and the version using the interval-censored events. The SCCS with exact event times returned an IRR estimate of 1.801 (95\% CI: 1.536, 2.112), which is fairly close to the original estimate of 1.957 using a constant baseline intensity specification. Table~\ref{tab::applied_example_sens} gives the resulting estimates based on interval-censored data, as in the main text. The performance of the proposed estimator is somewhat worse in this case, with estimates ranging from 1.294 to 1.804, depending on the censoring width. Note, however, that the 95\% CI always include the reference value of 1.801. The naive imputation methods show a larger bias for all censoring widths, as in the main analysis. Figure~\ref{fig::example_est_origin_spline} additionally shows the underlying censoring-grid-origin specific estimates, similar to Figure~\ref{fig::example_est_origin}.

\begin{table}[!htb]
	\centering
	\begin{tabular}{llcc}
		\toprule
		$w$ & Method & $\exp(\hat{\beta})$ [95\% CI] & SD($\hat{\beta}$) \\
		\midrule
		\multirow{4}{*}{$7$} & IC SCCS & 1.804 [1.528, 2.129] & 0.008\\
		& SCCS (midpoint) & 1.767 [1.505, 2.074] & 0.014\\
		& SCCS (endpoint) & 1.584 [1.338, 1.875] & 0.033\\
		& SCCS (random) & 1.722 [1.465, 2.025] & 0.022\\
		\midrule
		\multirow{4}{*}{$30$} & IC SCCS & 1.401 [1.069, 1.835] & 0.085\\
		& SCCS (midpoint) & 1.208 [1.003, 1.455] & 0.114\\
		& SCCS (endpoint) & 0.836 [0.664, 1.054] & 0.183\\
		& SCCS (random) & 1.151 [0.953, 1.391] & 0.067\\
		\midrule
		\multirow{4}{*}{$60$} & IC SCCS & 1.307 [0.833, 2.051] & 0.157\\
		& SCCS (midpoint) & 1.062 [0.871, 1.294] & 0.142\\
		& SCCS (endpoint) & 0.873 [0.682, 1.116] & 0.200\\
		& SCCS (random) & 1.048 [0.861, 1.275] & 0.092\\
		\midrule
		\multirow{4}{*}{$90$} & IC SCCS & 1.294 [0.789, 2.123] & 0.249\\
		& SCCS (midpoint) & 1.047 [0.856, 1.280] & 0.175\\
		& SCCS (endpoint) & 0.916 [0.703, 1.196] & 0.197\\
		& SCCS (random) & 1.051 [0.863, 1.279] & 0.109\\		
		\bottomrule
	\end{tabular}
	\caption{Average IRR ($\exp(\hat{\beta})$), associated 95\% CI and the standard deviation of the estimates over all $w$ artificial censoring grid origins ($\operatorname{SD}(\hat{\beta})$) for different censoring widths $w$ and for all considered methods in the applied example. All estimates were rounded to the third decimal place. Here, the IC SCCS method used an M-spline specification for the baseline intensity with knots at $t \in \{400, 500, 600, 700\}$, whereas the imputation based methods used a comparable natural spline based specification.}
	\label{tab::applied_example_sens}
\end{table}

\end{document}